%% file: main.tex
\documentclass[a4paper,fleqn]{cas-dc}
\usepackage[numbers]{natbib}
\usepackage{amsmath,amssymb}
\usepackage{graphicx}
\usepackage{algorithm}
\newif\ifjnca
\jncatrue
\input{macros}

\begin{document}
\let\WriteBookmarks\relax
\def\floatpagepagefraction{1}
\def\textpagefraction{.001}
\let\printorcid\relax

\shorttitle{Forest Phase Alignment for Wide-Area 3-Queue Cyclic Queuing and Forwarding}
\shortauthors{Ling et~al.}
\title[mode = title]{Beyond Acyclic Dependencies: Forest Phase Alignment for Wide-Area 3-Queue Cyclic Queuing and Forwarding}

\author[1,2]{Chenxi Ling}[style=chinese]

\author[2]{Jian Cheng}[style=chinese]
\cormark[1]

\author[2]{Shuangping Zhan}[style=chinese]

\author[1,2]{Yan Liu}[style=chinese]

\author[1,2,3]{Yi Wang}[style=chinese]
\cormark[1]

\affiliation[1]{organization={Southern University of Science and Technology},
    city={Shenzhen},
    postcode={518055},
    country={China}}

\affiliation[2]{organization={Pengcheng Laboratory},
    city={Shenzhen},
    postcode={518055},
    country={China}}

\affiliation[3]{organization={Heyuan Bay Area Digital Economy Technology Innovation Center},
    city={Heyuan},
    postcode={517025},
    country={China}}

\cortext[cor1]{Corresponding authors: Yi Wang (email: wy@ieee.org) and Jian Cheng (email: chengj@pcl.ac.cn)}

\input{00_abstract}
\begin{abstract}\relax
\PaperAbstract
\end{abstract}


\maketitle
\input{01_introduction}

\input{02_background}

\input{03_model}
\input{04_design}

\input{05_analysis}
\input{06_evaluation}

\input{07_related}
\input{08_conclusion}

\appendix
\makeatletter
\renewcommand\@seccntformat[1]{\ifstrequal{#1}{section}{Appendix~}{}\csname the#1\endcsname\@seccntDot\hskip 0.5em}
\makeatother
\numberwithin{equation}{section}
\counterwithin{figure}{section}
\counterwithin{table}{section}
\input{parts_order}

\end{document}

%% file: macros.tex
\newcommand{\mechname}{FPA}
\newcommand{\mechnamefull}{Forest Phase Alignment}

\newcommand{\citepaperone}{\cite{paper1}}

\newtheorem{definition}{Definition}
\newtheorem{theorem}{Theorem}
\newtheorem{lemma}{Lemma}
\newtheorem{proposition}{Proposition}

\newtheorem{applemma}{Lemma}[section]
\newtheorem{appproposition}[applemma]{Proposition}
\newtheorem{appcorollary}[applemma]{Corollary}

\makeatletter
\newenvironment{formalversion}[2]{\@opargbegintheorem{#1}{\ref{#2}}{formal version}\ignorespaces}{\@endtheorem}
\makeatother
\newenvironment{formalpart}[1]{\par\medskip\noindent\textbf{#1.}\ \ignorespaces}{\par\medskip}
\ifjnca
\ExplSyntaxOn
\keys_define:nn { cas / fig }
  { unknown .code:n = { \tl_if_blank:nT { #1 } { \tl_set:Nx \l_fig_pos_tl { \l_keys_key_str } } } }
\ExplSyntaxOff
\fi
\makeatletter
\@ifundefined{proof}{\newenvironment{proof}[1][Proof]{\par\medskip\noindent\textit{#1.}\ \ignorespaces}{\par\medskip}}{}
\@ifundefined{qed}{\newcommand{\qed}{\hbox{}\hfill$\Box$}}{}
\makeatother

\newcommand{\us}{\ensuremath{\,\mu\mathrm{s}}}
\newcommand{\port}[1]{\texttt{#1}}

%% file: 00_abstract.tex
\newcommand{\PaperAbstract}{%
Wide-area deterministic networks must bound delay despite long links and limited clock precision. In these networks,
3-queue cyclic queuing and forwarding (CQF) gives a deterministic per-hop delay with only frequency synchronization, as
its third queue absorbs long link delays. However, a phase gap between consecutive ports can add up to one slot of
delay per hop. Effective Phase Alignment (EPA) reduces this delay port by port along acyclic port dependencies, but
flows between end stations can make them cyclic. Around each cycle, the signed sum of the phase gaps modulo the slot
length is a residual that offsets can redistribute but not remove. We prove that choosing all offsets jointly is
NP-complete in its decision version for rational data in the exact delay model. Nevertheless, some optimal offsets
align a spanning forest of the dependencies. Forest Phase Alignment (FPA) selects such a forest by local search and
aligns it, sending ports included. FPA can run in place of EPA. For nonempty flow sets with integer data, its average
queuing delay is at most that of EPA in every configuration. It reaches the delay of time-synchronized CQF when the
dependencies themselves form a forest. On a ring with 100 to 1000 flows between end stations, FPA's average queuing
delay over sampled configurations is 1.9\% to 4.0\% above that of time-synchronized CQF, against 7.1\% to 11.8\% for
EPA. On sampled random regular graphs of degree 2 to 7, these values are 4.6\% to 13.1\% and 9.7\% to 19.0\%,
respectively.}

\newcommand{\PaperKeywords}{Deterministic Networking \sep Cyclic Queuing and Forwarding \sep Queuing Delay \sep Phase
Alignment \sep Spanning Forest \sep NP-Completeness}

%% file: 01_introduction.tex
\section{Introduction}\label{sec:intro}

Industrial automation, electrical utilities and cellular radio networks carry flows that require deterministic
delivery~\cite{grossman2019deterministic}, including across wide-area networks. In an IP radio access network (IPRAN),
for example, rings of switches carry industrial and power-grid control traffic alongside mobile fronthaul and backhaul
flows~\cite{paper1}. Cyclic queuing and forwarding (CQF), specified in IEEE 802.1Qch~\cite{IEEE_802_1Qch}, provides
deterministic per-hop delay for these flows. It divides time into slots of length $T$, and each output port alternates
between two queues so that frames received in one slot are transmitted in the next. The cycle-level queuing delay per
hop is therefore one slot. This 2-queue scheme requires all nodes to share a common time base and link delays to be
short relative to the slot length. Wide-area networks, however, have long links and limited clock precision. To
accommodate these conditions, 3-queue CQF introduces a third queue that absorbs long link delays, and it requires only
frequency synchronization~\cite{Finn2021CQF}. All ports then operate at the same slot rate, but their slot phases may
differ. This phase mismatch can introduce additional delay. The phase gap between the slots of consecutive output ports
along a flow path is termed the effective phase difference (EPD). This gap can cause frames within a receiving window to
miss the next transmission slot and wait for the slot after next. The queuing delay at that hop then exceeds $T$ and can
approach $2T$. Over $h$ hops, the worst-case delay bound therefore increases from $hT$ to $2hT$.

Effective Phase Alignment (EPA)~\citepaperone{} reduces this phase-dependent delay through configuration alone. Each
output port has a transmission offset that shifts all its slots, and adjusting the downstream offset by the phase gap
aligns the two ports. However, a port may receive flows from multiple upstream ports with different phase gaps. Given
the upstream offsets, EPA therefore assigns each port the offset that minimizes the flow-weighted average queuing delay
across these flows. It configures ports sequentially, processing each port after its upstream ports. This ordering is
possible only if the port dependencies contain no directed cycles, a condition satisfied when all flows start or end at
a common root and follow shortest-hop paths. Flows between end stations need not share a common root and can introduce
cycles. On the IPRAN ring evaluated in this work, every sampled configuration of such flows contains at least 15
independent cycles when edge directions are ignored. Each pair of consecutive output ports along a flow path forms a port
pair, and EPA removes port pairs from the dependency graph until no directed cycles remain. The per-port results
established for EPA account for neither the removed port pairs nor the joint optimization of all offsets, which that
paper leaves for future work. An end station transmits its flows through a talker port, and EPA fixes all talker port
offsets at zero. For flows between randomly selected pairs of end stations on this ring, the average queuing delay under
EPA remains 8.3\% to 11.8\% above one slot per hop in each sampled campaign. Each campaign comprises 1000
configurations with the same number of flows.

A cycle of port pairs can prevent alignment regardless of the directions of its constituent pairs. Around any cycle, the
signed sum of the phase gaps modulo the slot length depends only on the link delays. Every transmission offset and every
clock offset on the cycle appears in it twice with opposite signs and therefore cancels out. We refer to this sum as the
cycle residual. A nonzero residual forces at least one port pair on the cycle to remain misaligned under every offset
assignment. Thus, removing port pairs to break directed cycles, as EPA~\cite{paper1} does, does not eliminate this
inherent misalignment. The remaining choice is how to distribute the misalignment across port pairs, which is jointly
determined by the offsets of all ports, including talker ports. Choosing these offsets to minimize the average queuing
delay defines the general alignment problem (GAP), whose decision version is NP-complete. In the underlying undirected
dependency graph, a spanning forest contains one spanning tree for each connected component, and all port pairs in the
forest can be aligned. Once they are, each port pair outside the forest forms a unique cycle with it, and its phase gap
equals the residual of that cycle traversed in the direction of the pair. There exists an optimal offset assignment that
aligns a spanning forest, so GAP reduces to selecting such a forest.

Finding an optimal spanning forest solves GAP and is therefore computationally hard. Accordingly, the first step of
\mechnamefull{} (\mechname{}) searches for a low-cost spanning forest. Each port pair outside the forest incurs a cost
equal to its flow count multiplied by the additional delay induced by its phase gap. The search replaces one forest port
pair with one non-forest port pair at a time, preserving the spanning forest structure and accepting only exchanges that
reduce the total cost. It also includes a branch initialized from the EPA offsets, ensuring that the average queuing
delay of \mechname{} never exceeds that of EPA. Starting from zero offsets, the second step aligns all port pairs in the
selected forest and determines the offsets of talker ports as well. \mechname{} uses the same inputs as EPA and returns
one transmission offset per port, so it can run in place of EPA. \mechname{} is a local search, and we claim no
approximation ratio. Under the cycle-level delay model of~\cite{paper1} with integer input data
(Section~\ref{sec:model}), this paper makes four contributions.

\begin{itemize}\setlength{\itemsep}{0pt}\setlength{\parsep}{0pt}
\item We formalize GAP, prove that its decision version is NP-complete and show that some optimal offset assignment
aligns a spanning forest.

\item We design \mechname{}, which selects and aligns a spanning forest, treating talker port offsets as decision
variables. Its flow-weighted average queuing delay is no greater than that of EPA in every configuration.

\item We prove that \mechname{} achieves the queuing delay of time-synchronized CQF for every flow when the port pairs
form no cycle of either direction. We also derive a lower bound on the optimal delay that provides an instance-specific
upper bound on the delay gap between the offset assignment returned by \mechname{} and an optimal assignment.

\item On the IPRAN ring with flows between randomly selected pairs of end stations, \mechname{} reduces the excess delay
of EPA above one slot per hop by 64.9\% to 65.9\% in each sampled campaign.
\end{itemize}

Section~\ref{sec:background} reviews CQF and EPA, and Section~\ref{sec:model} defines GAP. Sections~\ref{sec:design}
to~\ref{sec:evaluation} present the design, analysis and evaluation of \mechname{}. Section~\ref{sec:related} discusses
related work, and Section~\ref{sec:conclusion} concludes with future work.
Appendices~\ref{app:A_proofs_structure_complexity} to~\ref{app:C_proofs_analysis} give the formal statements and the key
steps of the proofs.

%% file: 02_background.tex
\section{Background and Problem}\label{sec:background}

This section reviews CQF and EPA and uses a running example to show why cycles of port dependencies with nonzero
residuals prevent full alignment under any offset assignment.

\subsection{CQF in Wide-Area Networks}\label{sec:cqf}

\begin{figure}[t]
\centering
\includegraphics[width=\columnwidth]{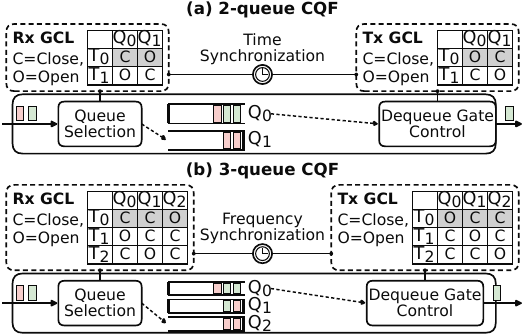}
\caption{Cyclic queuing and forwarding model, after~\cite{10279191} and~\cite{paper1}.}
\label{fig:queues}
\end{figure}

Fig.~\ref{fig:queues}(a) shows a CQF output port as specified in IEEE 802.1Qch~\cite{IEEE_802_1Qch}. CQF divides time
into slots of length $T$. In each slot $T_n$, the receiving and transmitting gate control lists (Rx GCL and Tx GCL) open
one of the two queues for reception and the other for transmission. Every frame of a time-triggered (TT) flow is
therefore transmitted in the slot immediately following its arrival slot~\cite{paper1}. In the figure, the shaded rows
indicate the current slot $T_0$, the dashed arrows identify the queues used for reception and transmission in that slot,
and bars denote closed gates. Pink and green frames represent two distinct flows. The cycle-level queuing delay per hop
is thus one slot, providing the deterministic per-hop delay illustrated in Fig.~\ref{fig:cqf}(a).

As in~\cite{paper1}, the cycle-level queuing delay is the interval from the start of a receiving window to the start of
the transmission slot assigned to the frames in that window. For a given offset configuration, this delay is fixed for
each port pair and differs from the time an individual frame spends in a queue. The one-slot delay described above
requires every frame transmitted in a slot to arrive within the corresponding receiving window at the downstream node.
This requirement depends on a common time base across all nodes and on link delays that are short relative to $T$. To
prevent frames from arriving in the next slot, each port remains idle during a dead time at the end of the slot,
approximately equal to the link delay, as indicated by the dashed arrow in Fig.~\ref{fig:cqf}(a). Longer link delays
therefore reduce the portion of each slot available for transmission. These constraints make 2-queue CQF suitable for
local area networks but hard to apply in wide-area networks. There, long propagation delays, switch processing jitter and
limited clock precision can push frames outside their receiving windows.

To address these limitations, 3-queue CQF was proposed for wide-area deterministic networks and requires only frequency
synchronization~\cite{Finn2021CQF}. All nodes operate at the same slot frequency, but the slot phases of different output
ports may differ. The third queue decouples frame reception and transmission slots (Fig.~\ref{fig:queues}(b)), absorbing
propagation delay and synchronization inaccuracy while preserving deterministic forwarding~\cite{paper1}. However, phase
differences between consecutive output ports can introduce additional queuing delay by causing frames to miss the next
transmission slot and wait for the slot after next. In Fig.~\ref{fig:cqf}(b), the receiving window starts $0.4T$ after
the beginning of a transmission slot at the downstream port, so frames in that window are assigned to the slot after
next. Their cycle-level queuing delay is therefore $1.6T$ rather than $T$. When a receiving window starts just after a
transmission slot begins, the cycle-level queuing delay approaches $2T$, yielding a worst-case delay bound of $2hT$ over
$h$ hops.

\subsection{Effective Phase Alignment}\label{sec:epa}

\begin{figure*}[t]
\centering
\includegraphics[width=\textwidth]{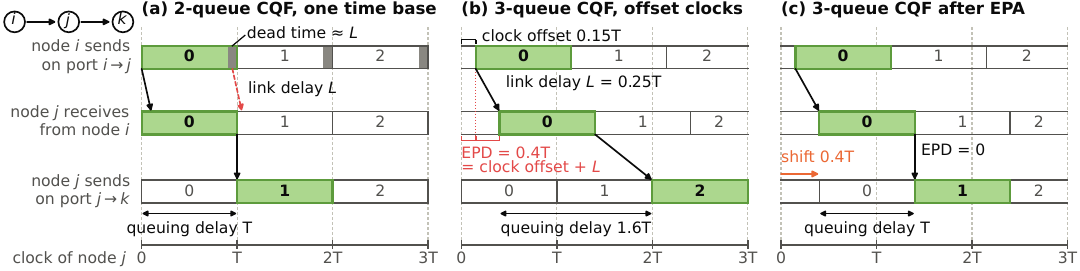}
\caption{Timelines of CQF. Each port numbers its own slots, and green marks the slot of frames that the panel follows.
Panels (b) and (c) are adapted from~\cite{paper1}.}
\label{fig:cqf}
\end{figure*}

The EPD quantifies this phase gap for a port pair~\cite{paper1}, defined as two consecutive output ports along a flow
path. For example, the output port from node $i$ to node $j$ and the output port from node $j$ to node $k$ form a port
pair. The cycle-level queuing delay of the pair is $T$ when the EPD is zero and $2T$ minus the EPD otherwise. Each output
port has a transmission offset that shifts all its slots. The offset of the port from $i$ to $j$ is $B_{i,j}$. Given the
link delay $L_{i,j}$ and the clock offsets $O_i$ and $O_j$ at the two nodes, the EPD of the pair is
\begin{equation}\label{eq:epd}
\mathrm{EPD}_{i,j,k}=\big(L_{i,j}+B_{i,j}-B_{j,k}-(O_i-O_j)\big)\bmod T.
\end{equation}
Link delays are fixed, and aligning clocks requires time synchronization. Transmission offsets, however, are
configurable. Increasing the transmission offset of the downstream port by the EPD aligns the pair and reduces its
cycle-level queuing delay to $T$ (Fig.~\ref{fig:cqf}(c)).

These transmission offsets define an alignment layer that determines the slot mapping between ports. A separate
scheduling layer assigns injection slots on this mapping~\cite{paper1}. The talker of a flow is the end station that
transmits it, and the corresponding output port is its talker port. An injection slot specifies when the talker injects
the flow, and injection time planning (ITP)~\cite{9155434} selects these slots. The mapping assigns frames to the next
transmission slot at an aligned port pair and to the slot after next otherwise. For a fixed mapping, the cycle-level
queuing delay at each port pair is therefore the same across all feasible injection schedules. EPA operates in the
alignment layer, configuring one output port at a time while leaving the scheduling layer unchanged.

At each output port, EPA selects the transmission offset that minimizes the flow-weighted average queuing delay over its
input port pairs, given the upstream offsets~\cite{paper1}. An input port pair is one in which the current port is the
downstream port. These pairs may have different EPDs, so a single offset in general leaves some of them misaligned.
Their EPDs also depend on the upstream offsets, so EPA requires those offsets to be finalized before optimizing the
offset of the current port.

To satisfy this requirement, EPA processes each port once in a topological order of an acyclic service
graph~\cite{paper1}. The port dependency graph represents the upstream dependencies among ports. Its vertices are output
ports, and its arcs are port pairs connecting consecutive output ports along flow paths. A topological order places each
port after all its upstream ports and exists only when the graph contains no directed cycles. To obtain such an order,
EPA removes the port pairs selected by the unweighted greedy heuristic of Eades et al.~\cite{eades1993fas} to break all
directed cycles. The resulting acyclic graph is the service graph. Ports with no input port pairs in this graph retain
zero offsets. These include all talker ports. Frames on the removed port pairs are still forwarded, but EPA excludes
these pairs from its per-port offset optimization. Throughout this paper, EPA refers to this complete procedure.

\subsection{Cyclic Port Dependencies}\label{sec:cycles}

The port dependency graph contains no directed cycle when all flows start or end at a common root and follow
shortest-hop paths~\cite{paper1}. The linear and ring flow sets considered in that paper have such a root. Without a
common root, flows between end stations can form cycles through their port pairs. Section~\ref{sec:evaluation} evaluates
flows between the east and west halves of a ring network. Every sampled configuration there contains at least 15
independent cycles. Cycles are independent if none can be formed by combining the others.

\begin{figure*}[t]
\centering
\includegraphics[width=\textwidth]{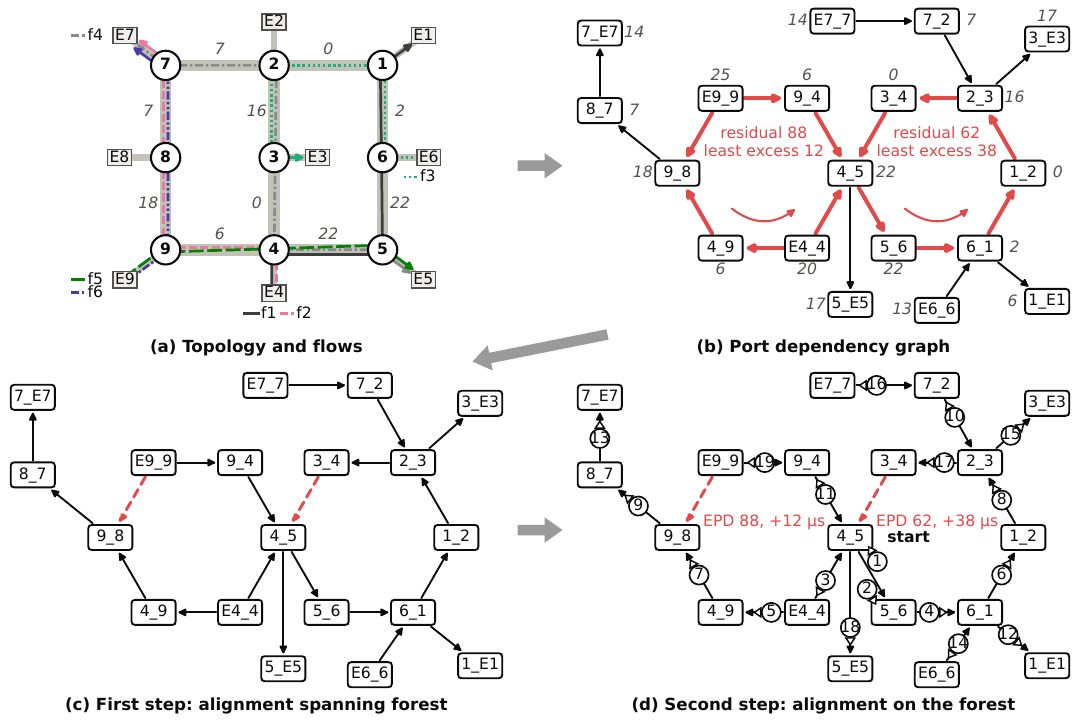}
\caption{Running example. (a) Nine switches, each switch $i$ with its end station E$i$, the link delays between switches in
italics, and six flows f1 to f6 between end stations. (b) The port dependency graph, whose arrows are port pairs, two
output ports that a flow uses one after the other. Port $u\_v$ is the output port of node $u$ toward node $v$, and the
italic number beside it is the delay of its link. Its thick red port pairs form two cycles, a directed one on the right
and one of mixed direction on the left. Each cycle is labeled with its residual and its least excess, the least extra
queuing delay that it forces on its flows, and its curved arrow gives the direction of the walk that sums the
residual. (c) The first step of FPA, the alignment spanning forest (black) and the two removed port pairs (red,
dashed). (d) The second step on the same forest. A circled number on a port pair gives the order of the 19 steps, and
the triangle beside it points to the port whose offset the step sets. The label start marks the core that pruning
leaves, and steps 1 and 2 set this core and then \port{5\_6} across one port pair. Each removed port pair is labeled with
its EPD under the offsets of FPA and, after a plus sign, the excess it pays. $T=100$\us{}, and link delays, residuals, EPDs and excesses are in microseconds.}
\label{fig:running}
\end{figure*}

The running example in Fig.~\ref{fig:running}(a) routes six TT flows between the end stations of a nine-switch grid.
Link delays and clock offsets are integers, and $T=100$\us{}. Fig.~\ref{fig:running}(b) shows the corresponding port
dependency graph, which contains 19 ports and 20 port pairs. The cycle rank counts the independent cycles. It equals the
number of port pairs minus the number of ports plus the number of weakly connected components, which are the connected
components of the graph when directions are ignored. This graph has one weakly connected component, so its cycle rank is
$20-19+1=2$. A cycle is directed if all its port pairs point in the same direction around it, and it has mixed direction
otherwise. Of the two independent cycles, the directed cycle passes through \port{1\_2}, \port{2\_3}, \port{3\_4},
\port{4\_5}, \port{5\_6} and \port{6\_1}, on the right of Fig.~\ref{fig:running}(b). The cycle of mixed direction passes
through \port{4\_5}, \port{9\_4}, \port{E9\_9}, \port{9\_8}, \port{4\_9} and \port{E4\_4}, on the left.
EPA~\cite{paper1} removes one port pair from the directed cycle, \port{3\_4}$\to$\port{4\_5}, and retains the cycle of
mixed direction because that cycle does not prevent a topological order. The four talker ports \port{E4\_4},
\port{E6\_6}, \port{E7\_7} and \port{E9\_9} retain zero offsets. Under the offsets of EPA, the port pair
\port{E9\_9}$\to$\port{9\_8} in the cycle of mixed direction still has an EPD of 80\us{}.

Link delays alone determine the signed sum of the EPDs modulo $T$ around any cycle of port pairs, so no choice of
offsets changes it. For a given walk around the cycle, a port pair has a positive sign if the walk follows its direction
and a negative sign otherwise. A walk that runs against a port pair goes from its downstream port back to its upstream
port, so the link delay at its upstream port is subtracted rather than added. By Eq.~\eqref{eq:epd}, the terms for
transmission offsets and clock offsets cancel in pairs, leaving only the link delays. Each port pair contributes the link
delay at its upstream port, and the signed sum of these delays modulo $T$ is the residual of the cycle. In
Fig.~\ref{fig:running}(b), the italic number beside each port denotes its link delay, and the curved arrow in each cycle
indicates the direction of the walk. The walk around the directed cycle starts at \port{1\_2} and follows every port
pair. The link delays at their upstream ports are 0, 16, 0, 22, 22 and 2\us{}, giving 62\us{} in total. On the cycle of
mixed direction, the link delays at the talker ports \port{E9\_9} and \port{E4\_4}, 25 and 20\us{}, each appear once with
each sign and cancel. The ports \port{9\_4} and \port{4\_9} share a link with a delay of 6\us{}, which appears twice with
a negative sign. The signed sum is $-12$\us{}, equivalent to 88\us{} modulo $T$.

A cycle with nonzero residual therefore has at least one misaligned port pair for any choice of offsets, so breaking
directed cycles alone does not eliminate misalignment. A misaligned port pair with EPD $e$ adds $T-e$ to the waiting
time of each flow traversing it, relative to an aligned port pair. The signed sum of the EPDs around a cycle is
congruent to its residual modulo $T$. The total extra wait across several misaligned port pairs is therefore at least
the smallest extra wait attainable with a single misaligned port pair on that cycle. Leaving only the corresponding port
pair misaligned attains the least extra wait for the cycle (Section~\ref{sec:excess}). Each port pair in the two cycles
carries one flow. On the directed cycle, the single misaligned port pair then has an EPD of 62\us{} and adds 38\us{}. On
the cycle of mixed direction, a single misaligned port pair traversed in its direction has an EPD of 88\us{} and adds
12\us{}. One traversed against its direction contributes with a negative sign, so it would have an EPD of 12\us{} and
add 88\us{}. The two cycles thus incur at least 38 and 12\us{}, respectively, the least excess of each shown in
Fig.~\ref{fig:running}(b). No choice of offsets brings all six flows to their floor. The floor is the queuing delay of
time-synchronized 2-queue CQF. For a flow over $h_f$ port pairs, it is $h_fT$, one slot per hop~\cite{paper1}.

On a directed cycle, a single misaligned port pair adds $T$ minus the residual to the waiting time of each flow
traversing it, so a small residual can cost almost a whole slot. Fig.~\ref{fig:running}(d) shows where FPA places the
two costs in this example, and Section~\ref{sec:design} explains how.

\subsection{Problem Statement}\label{sec:problem}

A cycle with nonzero residual makes some misalignment unavoidable, leaving the choice of how to distribute it among port
pairs. We therefore study the joint optimization of all transmission offsets, including talker port gate phases, to
minimize the flow-weighted average queuing delay. We refer to this problem as GAP. A talker port gate phase is the
transmission offset of a talker port, which EPA fixes at zero~\cite{paper1}. Allowing these offsets to vary enlarges the
decision space but does not change any cycle residual.

%% file: 03_model.tex
\section{The General Alignment Problem}\label{sec:model}

This section formalizes GAP, establishes its computational hardness and identifies the source of this difficulty. Five
premises apply throughout the paper and are not repeated in individual results. Delays follow the cycle-level model
of~\cite{paper1}. A feasible injection schedule exists on every slot mapping. The flow set is nonempty. Link delays, clock
offsets and the slot length $T$ are integers expressed in a common time unit, chosen as the microsecond in
Section~\ref{sec:evaluation}. The analysis uses exact arithmetic, a setting referred to as the exact model, and
Section~\ref{sec:setup} explains how the implemented model relates to this setting. Following that paper, we further
assume that effective phase information is accurate and that frequency synchronization remains stable during offset
configuration. Results that hold under weaker premises state these explicitly. 

\subsection{Model and Notation}\label{sec:notation}

We express the delay model of~\cite{paper1} in terms of ports and port pairs, using the notation in Table~\ref{tab:notation}.
Each output port $p=(u,v)$ has a transmission offset $B_p$, corresponding to $B_{u,v}$ in Eq.~\eqref{eq:epd}, regardless
of whether it belongs to an end station or a switch.

\begin{table}[t]
\centering
\caption{Notation.}
\label{tab:notation}
\small
\begin{tabular}{@{}l@{\hspace{0.7em}}l@{}}
\hline
Symbol & Meaning \\
\hline
$G=(N,E)$, $T$ & network, slot length \\
$L_{u,v}$, $O_u$ & link delay, clock offset of node $u$ \\
$f$, $\mathcal F$, $h_f$ & TT flow, flow set, number of port pairs \\
$p=(u,v)$, $B_p$, $B$ & port of $u$ toward $v$, its offset, an assignment \\
$D=(P,A,w)$ & port dependency graph (Definition~\ref{def:pdg}) \\
$R$, $D-R$ & removed port pairs, service graph \\
$\kappa_p$, $\mathrm{EPD}_{p,q}$ & link term, EPD, Eq.~\eqref{eq:epd} \\
$d_0$, $\pi$, $Q_f$, $h_fT$ & hop delay, excess, queuing delay of $f$, floor \\
$J$, $w(A)$ & total excess, total flow hops, Eq.~\eqref{eq:identity} \\
$\rho(C)$, $\mathrm{res}(C)$ & residual sum, residual (Definition~\ref{def:residual}) \\
$F$, $\beta_F$, $\Phi(F)$, $\nu$ & forest, potential, forest excess, cycle rank \\
\hline
\end{tabular}
\end{table}

\begin{definition}[Port dependency graph]\label{def:pdg}
For a flow set $\mathcal F$, the port pair of flow $f=(v_0,\dots,v_k)$ at position $i$, $0\le i\le k-2$, is the arc
$a_i(f)=\big((v_i,v_{i+1}),(v_{i+1},v_{i+2})\big)$. The port dependency graph $D=(P,A,w)$ consists of these arcs and
their endpoint ports, with each arc assigned a weight $w(a)$ equal to the number of pairs $(f,i)$ satisfying
$a_i(f)=a$. A flow traverses $h_f=\max(k-1,0)$ port pairs. The offset $B_p$ of a port $p$ with no predecessor,
called a source port, is a talker port gate phase, because every flow traversing that port starts at its node.
\end{definition}

The service graph $D-R$ is obtained by removing a set $R$ of port pairs that breaks all directed cycles in the port
dependency graph while retaining every port~\cite{paper1}. Under an offset assignment $B$, every port pair $(p,q)$
has an EPD, whether it is removed or retained. For $p=(i,j)$ and $q=(j,k)$, this is $\mathrm{EPD}_{i,j,k}$ in
Eq.~\eqref{eq:epd}, expressed as $\mathrm{EPD}_{p,q}(B)=(\kappa_p+B_p-B_q)\bmod T$. The link term
$\kappa_p=L_{i,j}-O_i+O_j$ does not depend on the transmission offsets. Each port pair contributes an excess $\pi$,
defined as its queuing delay minus $T$, to every flow traversing it. Throughout this paper,
$x\bmod T=x-T\lfloor x/T\rfloor$, and $x\equiv y$ means $x-y\in T\mathbb Z$. In the exact model, the cycle-level
queuing delay of that paper is
\begin{equation}\label{eq:delay}
d_0(e)=\begin{cases}T, & e=0,\\ 2T-e, & 0<e<T,\end{cases}\qquad \pi(e)=d_0(e)-T,
\end{equation}
and $Q_f(B)$ is the sum of these delays over all port pairs traversed by $f$. Since $d_0\ge T$, the queuing delay of
every flow is bounded below by its floor,
\begin{equation}\label{eq:floor}
Q_f(B)\ge Q^*_f=h_fT.
\end{equation}
The total queuing delay over all flows equals $T$ times the total number of flow hops plus the total excess $J(B)$.
Minimizing the average queuing delay is therefore equivalent to minimizing $J$. With $J(B)=\sum_{a\in
A}w(a)\,\pi(\mathrm{EPD}_a(B))$ and $w(A)=\sum_{a\in A}w(a)=\sum_fh_f$, the exact model yields
\begin{equation}\label{eq:identity}
\sum_{f\in\mathcal F}Q_f(B)=T\,w(A)+J(B).
\end{equation}

\subsection{The Cycle Residual}\label{sec:residual}

\begin{definition}[Closed walk, sign and residual]\label{def:residual}
A closed walk $C=(p_0,a_0,p_1,\allowbreak\dots,\allowbreak a_{m-1},p_m)$, $p_m=p_0$, connects each consecutive pair
$p_i$ and $p_{i+1}$ through an arc $a_i$ in either direction. The traversal sign of $a_i$ is $\sigma_i=+1$ if
$a_i=(p_i,p_{i+1})$ and $\sigma_i=-1$ otherwise. Let $t_i$ denote the tail, or upstream port, of $a_i$, and let
$L_p=L_{u,v}$ for $p=(u,v)$. The residual sum and residual of $C$ are defined as
\[\rho(C)=\sum_{i=0}^{m-1}\sigma_iL_{t_i},\qquad\mathrm{res}(C)=\rho(C)\bmod T.\]
$C$ is directed if all $\sigma_i=+1$. It is a cycle if its arcs are distinct and the ports $p_0,\dots,p_{m-1}$ are
also distinct. A cycle containing both signs is of mixed direction.
\end{definition}

\begin{lemma}[Cycle residual invariant]\label{lem:invariant}
For every closed walk $C$ and every offset assignment $B$,
\[\sum_i\sigma_i\,\mathrm{EPD}_{a_i}(B)\equiv\rho(C)\pmod T,\]
where the residual sum $\rho(C)$ depends only on the link delays along $C$.
\end{lemma}

The invariant holds because each transmission offset and each clock offset enters the signed sum along a closed walk
twice with opposite signs. If every port pair on a cycle were aligned, this sum would be zero, and the cycle residual
would therefore also be zero. Thus, a cycle with nonzero residual must contain at least one misaligned port pair under
every offset assignment, whether the cycle is directed or of mixed direction.
Appendix~\ref{app:A_proofs_structure_complexity} gives the proof.

\subsection{Definition and Complexity}\label{sec:gap}

\begin{definition}[GAP and GAP-DEC]\label{def:gap}
Given $(G,\mathcal F,\allowbreak L,O,T)$ with $\mathcal F\ne\emptyset$, GAP seeks an offset assignment $B$ that minimizes
$\frac1{|\mathcal F|}\sum_fQ_f(B)$, which is equivalent to minimizing $J$ by Eq.~\eqref{eq:identity}. For rational input
data and a rational threshold $K$, its decision version, GAP-DEC, asks whether some assignment $B$ satisfies
$\sum_fQ_f(B)\le K$.
\end{definition}

Unlike EPA~\cite{paper1}, GAP also treats the talker port gate phases as decision variables, and Theorem~\ref{thm:np}
applies to this expanded decision space. The injection slot of each flow remains a decision of the scheduling layer, and
GAP does not fix a set $R$ of removed port pairs in advance.

\begin{theorem}[Complexity]\label{thm:np}
For rational input data, the decision version of GAP is NP-complete in the exact model, even when every flow traverses
one port pair, every port pair carries one flow and the port dependency graph contains no directed cycles. The decision
problem remains NP-hard in the implemented model with $\varepsilon=10^{-6}$\us{}.
\end{theorem}

Intuitively, every cycle with nonzero residual must contain at least one misaligned port pair
(Section~\ref{sec:residual}). When cycles share a port pair, its EPD enters the signed sum of Lemma~\ref{lem:invariant}
for each of them and so couples the choices for their other port pairs. The locations and EPDs of the misaligned port
pairs must therefore be determined jointly across cycles. By Theorem~\ref{thm:np}, this joint optimization is NP-hard
even when every cycle has mixed direction. Formally, the proof encodes each instance of MAX-CUT, an NP-hard graph
problem~\cite{Karp1972,GareyJohnsonStockmeyer1976}, as an instance of GAP with $T=2$ and unit link delays.
Appendix~\ref{app:A_proofs_structure_complexity} provides the construction, the formal statements and the key steps of
the proofs.

Membership in NP follows from Lemma~\ref{lem:structure} in Section~\ref{sec:forests}, by which a spanning forest serves
as a certificate whose excess can be computed in polynomial time. The implemented model in Section~\ref{sec:setup} treats
an EPD below $\varepsilon$ as zero and therefore requires a scaled-up construction. The hard instances use link delays of
$T/2$, outside the range of 0 to 25\us{} sampled with $T=100$\us{} in the evaluation of~\cite{paper1}, and hardness within
that range has not been established. Unless P = NP, no polynomial-time algorithm can solve GAP optimally in general.

\subsection{Spanning Forests}\label{sec:forests}

Lemma~\ref{lem:structure} below turns the joint optimization of Section~\ref{sec:gap} into the choice of a spanning
forest. Aligning a spanning forest determines the EPDs of the port pairs outside it and thus which of them stay
misaligned.

\begin{definition}[Spanning forest, potential and $\Phi$]\label{def:forest}
A spanning forest $F\subseteq A$ consists of one spanning tree of the underlying undirected multigraph of each weakly
connected component of $D$. If $D$ has $c$ weakly connected components, $F$ leaves out $\nu=|A|-|P|+c$ arcs, the cycle
rank of $D$. For $a\notin F$, the fundamental cycle $C_F(a)$ consists of $a$ and the unique path in $F$ between its
endpoints and is walked in the direction of $a$. Its residual is $\mathrm{res}_F(a)=\mathrm{res}(C_F(a))$. The potential
$\beta_F$ is $0$ at the least port of each tree and satisfies $\beta_F(h)=\beta_F(t)+\kappa_t$ for every $(t,h)\in F$.
This potential is well defined because tree paths are unique. Finally,
$\Phi(F)=\sum_{a\in A\setminus F}w(a)\,\pi(\mathrm{res}_F(a))$.
\end{definition}

\begin{lemma}[Structure]\label{lem:structure}
The total excess $J$ has a minimum over all offset assignments, equal to the least $\Phi(F)$ over all spanning forests
$F$ of $D$. For every minimizing forest $F$, its potential $\beta_F$ attains this minimum. This minimum is independent of
the clock offsets.
\end{lemma}

The potential $\beta_F$ aligns every port pair in $F$. By Lemma~\ref{lem:invariant}, the EPD of every port pair outside
$F$ then equals the residual of its fundamental cycle, so $J(\beta_F)=\Phi(F)$. Conversely, if the aligned port pairs of
an assignment leave a weakly connected component in several connected parts, shift all offsets of one part together in
a direction that does not increase $J$. Each shift changes $J$ linearly until one more port pair becomes aligned.
Repeating such shifts yields an assignment that aligns a spanning forest and has the same excess as its potential. Thus
no assignment has $J$ below the least $\Phi$ (Appendix~\ref{app:A_proofs_structure_complexity}). The floor is
therefore reachable exactly when every fundamental cycle has residual zero. Since the residuals that set $\Phi$ depend
only on link delays, the optimal value is independent of clock offsets, whereas the excess of a fixed assignment such as
$B\equiv0$ may depend on them. In this spanning forest formulation, the difficulty of GAP lies entirely in the choice of
$F$, which Section~\ref{sec:design} addresses.

%% file: 04_design.tex
\section{Forest Phase Alignment}\label{sec:design}

\subsection{Overview}\label{sec:overview}

Building on the spanning forest formulation, \mechname{} sets all transmission offsets in two steps
(Algorithm~\ref{alg:fpa}). It first selects a spanning forest $F$ of the port dependency graph and then aligns every port
pair of $F$. We call $F$ the alignment spanning forest. The removed port pairs are $R=A\setminus F$, and $F$ is the
service graph of \mechname{}. Neither the topology nor the port dependency graph has to be a forest. The feedback arc set
of EPA~\cite{paper1} only has to break the directed cycles. The heuristic of Eades et al.\ keeps such a set small by
count or by weight~\cite{eades1993fas}, and EPA uses its unweighted variant. The set $R$ also breaks the cycles of mixed
direction, and each removed port pair costs its flow count times the excess of the residual of its fundamental cycle.
After alignment the total excess is the sum of these costs, $\Phi(F)$ (Proposition~\ref{prop:fpa}), so the first step
evaluates each candidate forest by $\Phi$. Finding the best forest solves GAP, which Theorem~\ref{thm:np} shows to be
NP-hard, so \mechname{} runs a local search from two starting forests.

\subsection{Choosing the Forest}\label{sec:first-step}

On each weakly connected component, the first step runs two branches that differ only in their starting forests. Branch A
turns the offsets of EPA into a spanning forest without raising the excess, and branch M starts from a forest of
maximum flow count. Branch A first refines the offsets of EPA with the shifts of Section~\ref{sec:forests}, a procedure
we call polishing. Each shift takes a group of ports that aligned port pairs connect and moves all of them by the same
amount, so these port pairs stay aligned. It moves in the direction in which $J$ does not grow and stops when a port pair
with exactly one endpoint in the group becomes aligned. Polishing repeats such shifts until the aligned port pairs
connect the component and keeps a spanning forest of them. Branch M builds its forest with Kruskal's algorithm, so its
removed port pairs carry the least total flow count. Both branches then trade single port pairs while $\Phi$ strictly
falls.

An exchange adds a port pair $x\notin F$ and removes a port pair $y\in F$ on the fundamental cycle of $x$, which gives
another spanning forest. The search scans the exchanges in the order of the port names, accepts the first one that
lowers $\Phi$ and then scans again. It stops when a complete scan finds no improving exchange or when the number of
accepted exchanges reaches the number of port pairs in the component. Since $\Phi$ adds up over the components, the
branches compete on each one, and a tie goes to branch A. Because branch A starts from the offsets of EPA and no later
step raises the excess, the average queuing delay of \mechname{} in each configuration is no greater than that of EPA
(Proposition~\ref{prop:fpa}).

\begin{algorithm}[t]
\caption{The two steps of \mechname{}. Algorithms~\ref{alg:forest} and~\ref{alg:align} give them line by line.}
\label{alg:fpa}
\small
\begin{tabular}{@{}r@{\hspace{0.5em}}p{0.9\columnwidth}@{}}
\multicolumn{2}{@{}p{0.95\columnwidth}@{}}{\textbf{Input} the port dependency graph $D=(P,A,w)$ and integer $L$, $O$ and $T$}\\
\multicolumn{2}{@{}p{0.95\columnwidth}@{}}{\textit{First step, the alignment spanning forest}}\\
1 & $B^{\mathrm{EPA}}\gets$ the offsets of EPA\\
2 & \textbf{for} each weakly connected component $W$ of $D$ with a port pair \textbf{do}\\
3 & \quad $F_A\gets$ a spanning forest of $W$ that polishing $B^{\mathrm{EPA}}$ aligns\\
4 & \quad $F_M\gets$ a spanning forest of $W$ of maximum flow count\\
5 & \quad improve $F_A$ and $F_M$ by single exchanges while $\Phi$ falls\\
6 & \quad $F_W\gets$ the one of smaller $\Phi$, a tie going to $F_A$\\
7 & $F\gets\bigcup_WF_W$ and $R\gets A\setminus F$\\
\multicolumn{2}{@{}p{0.95\columnwidth}@{}}{\textit{Second step, alignment on $F$ from $B\equiv0$}}\\
8 & prune $F$ into the layers $H_1,\dots,H_K$, and let $H_0=F$\\
9 & align each core component of $H_K$ with a port pair\\
10 & \textbf{for} $j=K-1$ \textbf{down to} $0$ \textbf{do}\\
11 & \quad \textbf{for} each port $p$ of degree one in $H_j$ \textbf{do}\\
12 & \quad\quad $B_p\gets\mathrm{EPD}_{r,p}(B)$ if its port pair is $(r,p)$\\
13 & \quad\quad $B_p\gets(-\mathrm{EPD}_{p,s}(B))\bmod T$ if it is $(p,s)$\\
14 & \textbf{if} the average queuing delay under $B$ exceeds that under $B^{\mathrm{EPA}}$ by more than $10^{-9}$ \textbf{then} $B\gets B^{\mathrm{EPA}}$\\
15 & \textbf{return} $F$, $R$ and $B$\\
\end{tabular}
\end{algorithm}

In the running example EPA leaves an excess of 129\us{}. Branch A wins, and \mechname{} keeps its forest, shown in
Fig.~\ref{fig:running}(c). Like EPA it removes \port{3\_4}$\to$\port{4\_5}, and it also removes
\port{E9\_9}$\to$\port{9\_8} of the cycle of mixed direction. The fundamental cycles of these two port pairs have
residuals 62 and 88\us{}, respectively. Each pair carries one flow and so costs the excess of its residual, $100-62$
and $100-88$\us{}. Thus $\Phi(F)=38+12=50$\us{}.

\subsection{Aligning the Forest}\label{sec:second-step}

The second step starts from zero offsets, prunes the forest leaf by leaf in rounds and reinserts the removed ports in
reverse order. Each reinserted port gets the offset that sets the EPD of its only port pair at that stage to zero. Each
pruning round removes all degree-one ports from components with three or more ports and the head port from each
two-port component. Pruning continues until no component shrinks, and on a spanning forest the remaining core is one
port per tree. A reinserted port $p$ whose port pair $(r,p)$ enters it gets forward alignment,
$B_p\gets\mathrm{EPD}_{r,p}(B)$. One whose port pair $(p,s)$ leaves it gets backward alignment,
$B_p\gets(-\mathrm{EPD}_{p,s}(B))\bmod T$. Every port is written at most once, and every port pair of $F$ ends aligned.

\mechname{} itself runs this step only on spanning forests. However, the ablation of Section~\ref{sec:where} also runs
it on the service graph of EPA, so we give the rule for every service graph without a directed cycle. Pruning such a
graph can leave a core with port pairs, in which case the second step writes the core first. It visits the ports of
each core component in topological order. Each port with a port pair into it takes the per-port choice of
EPA~\cite{paper1}. Of the port pairs that enter the port, this choice
aligns the one whose alignment gives them the least flow-weighted average queuing delay. Degree-one alignment then
reinserts the other ports, as in the forest case. When the service graph is not a spanning forest,
Appendix~\ref{app:C_proofs_analysis} gives only a conditional bound for the offsets that the second step writes
(Corollary~\ref{cor:conditional}).

Backward alignment writes the talker port gate phases, which EPA keeps at zero~\cite{paper1}. A talker port has no port
pair that enters it, so only backward alignment can write it. Each such write aligns the forest port pair that leaves
the talker port. In the running example pruning takes six rounds and leaves the core \port{4\_5} without a port pair
(Fig.~\ref{fig:running}(d)). Backward alignment then sets the talker port gate phases of \port{E4\_4}, \port{E6\_6},
\port{E7\_7} and \port{E9\_9} to 90, 17, 26 and 98\us{}, respectively.

A global valve restores the offsets of EPA when the average queuing delay of the result exceeds theirs by more than
$10^{-9}$\us{}. It tests only this average, so every flow gets back its queuing delay under EPA only when the valve
acts. For \mechname{} the valve never acts, as Proposition~\ref{prop:fpa} below states.

\subsection{Properties and Deployment}\label{sec:properties}

\begin{proposition}[Properties of \mechname{}]\label{prop:fpa}
Let the data be integers and the flow set nonempty. \mechname{} returns a spanning forest $F$ of the port dependency graph
as its service graph, and its global valve does not act. The returned offsets have excess $\Phi(F)$, which is no greater
than the excess of EPA. The flow-weighted average queuing delay of \mechname{} is therefore no greater than that of EPA
in every configuration, although the guarantee does not extend to individual flows. If every weakly connected component
of the port dependency graph has cycle rank at most one, $\Phi(F)$ is the optimum. If the exchange search ends with a
complete scan, no single exchange lowers $\Phi(F)$. \mechname{} is deterministic.
\end{proposition}

The bound on the average queuing delay follows from branch A, as Section~\ref{sec:first-step} explains. Optimality at
cycle rank at most one holds because a component with one independent cycle has one spanning tree for each choice of the
port pair removed from that cycle. Any two such trees differ by a single exchange, so the search reaches an optimal
tree. Appendix~\ref{app:B_proofs_design} gives the formal statement and the key steps of the proof. In general
\mechname{} is a local search, and we claim no approximation ratio. It returns the offsets that its second step writes
on the fixed forest $F$ from zero offsets. A lower bound of Section~\ref{sec:analysis} therefore gives, on each
instance, an upper bound on the gap between these offsets and an optimal assignment. Section~\ref{sec:distance} reports
these bounds and, on small instances, the measured gaps.

For $n$ ports, $m$ port pairs and cycle rank $\nu$, \mechname{} takes $O(n^2+nm+m\log m+(m+1)\nu nm)$ time per
configuration, which simplifies to $O(\nu nm^2)$ when $\nu\ge1$. The last term comes from the exchange search, and
Appendix~\ref{app:B_proofs_design} derives every term.

\mechname{} changes only the transmission offsets configured in the network, and the removed port pairs keep carrying
their flows. It runs offline on the same inputs as EPA, namely the topology, the flow paths, the link delays and the
clock offsets. Link delays and clock offsets enter only through the EPDs, so \mechname{} can also run on the EPDs measured at run time
without time synchronization, as EPA does~\cite{paper1}. It also returns the same kind of output as EPA, one transmission offset per port and the slot mapping
that these offsets define. \mechname{} can therefore replace EPA and leave the scheduling layer unchanged.
ITP~\cite{9155434} then plans the injection slots on the new mapping as before. This paper makes no claim on admission,
schedulability or deadlines.

%% file: 05_analysis.tex
\section{Analysis}\label{sec:analysis}

This section proves the two properties of \mechname{} that concern the excess and the floor.

\subsection{Where the Excess Comes From}\label{sec:excess}

Theorem~\ref{thm:decomp} gives an exact decomposition of the excess produced by the second step on any spanning forest,
including forests other than the one selected by \mechname{}.

\begin{theorem}[Exact decomposition on a spanning forest]\label{thm:decomp}
Let the service graph be a spanning forest $F$ of the port dependency graph. Let $B$ be the offsets that the second step of
\mechname{} writes from zero offsets in exact arithmetic, before its global valve. Then
\[\sum_fQ_f(B)=T\,w(A)+\sum_{a\notin F}w(a)\,\pi(\mathrm{res}_F(a)),\]
which equals the sum of the floors plus $\Phi(F)$. For every set of cycles $C_j$ that share no port pair,
$\Phi(F)-\sum_j\beta(C_j)$ is an upper bound on $J(B)-\min J$, with $\beta(C)$ the least excess that the residual of $C$
forces (Appendix~\ref{app:C_proofs_analysis}). For \mechname{} on a nonempty flow set with integer data, $B$ is the
assignment that \mechname{} returns.
\end{theorem}

A removed port pair whose fundamental cycle has residual zero pays nothing, so the number of removed port pairs alone
does not determine the excess. For a fixed forest, this excess depends on the link delays but not on the clock offsets.
The proof first shows that the second step aligns every port pair of $F$. Lemma~\ref{lem:invariant} then identifies the
EPD of each removed port pair with the residual of its fundamental cycle, and Eq.~\eqref{eq:identity} yields the total
delay.

To derive the lower bound, consider a cycle $C$ with $\mathrm{res}(C)\ne0$. By Lemma~\ref{lem:invariant}, either the
excesses of its port pairs with sign $+1$ add up to at least $T-\mathrm{res}(C)$, or those with sign $-1$ add up to at
least $\mathrm{res}(C)$. Each port pair pays its flow count times its excess, so the port pairs of $C$ pay at least
$\beta(C)$. Here $\beta(C)$ is the least of the values $w(a)(T-\mathrm{res}(C))$ over the port pairs $a$ of $C$ with sign
$+1$ and the values $w(a)\,\mathrm{res}(C)$ over those with sign $-1$. More generally, a cycle family gives each cycle a
weight so that the weights of the cycles through any port pair sum to at most one. The weighted sum of their bounds is
then a lower bound on the total excess of every assignment (Appendix~\ref{app:C_proofs_analysis}).

In the running example Theorem~\ref{thm:decomp} gives the total queuing delay $2300+50=2350$\us{}, the floors plus
$\Phi(F)$. The two cycles of Fig.~\ref{fig:running}(b) share the port \port{4\_5} but no port pair, and their residuals
force at least 38 and 12\us{}. The resulting lower bound of 50\us{} equals $\Phi(F)$, so the returned offsets are optimal
on this instance. This is a worked example and not evidence for the theorem. Section~\ref{sec:distance} measures how
loose the bound is on small instances.

\subsection{Reaching the Floor}\label{sec:floor}

A port dependency graph satisfies the forest condition when its underlying undirected multigraph has no cycle. Opposite
port pairs count as two edges of this multigraph, so the condition excludes both directed cycles and cycles of mixed
direction. It concerns the dependencies that the flow set induces, not the network topology itself. It is also distinct
from the alignment spanning forest that \mechname{} always selects. A port dependency graph may contain no directed cycle
and still violate the forest condition. The running example, with cycle rank two, violates this condition.

\begin{theorem}[Exactness under the forest condition]\label{thm:forest}
Let the port dependency graph of a nonempty flow set satisfy the forest condition. Then the second step of \mechname{}, run
on the port dependency graph from zero offsets in exact arithmetic, aligns every port pair. Every flow thus has queuing
delay $h_fT$, its floor, and no assignment gives any flow a smaller queuing delay.
\end{theorem}

Under the forest condition $D$ is its only spanning forest. The second step therefore runs on all of $D$, and pruning
leaves a core without port pairs. Each reinserted port sets the EPD of its only port pair at that stage to zero. Every
port is written at most once, from zero, and no later write changes an aligned port pair. Every port pair thus ends
aligned, every flow reaches its floor and the global valve never acts (Appendix~\ref{app:C_proofs_analysis}).

\mechname{} therefore removes no port pair either and reaches the same floor (Proposition~\ref{prop:fpa}). On flow sets
that satisfy the forest condition, 3-queue CQF with frequency synchronization thus matches the queuing delay of
time-synchronized 2-queue CQF. In-tree flow sets, such as the linear flow set of~\cite{paper1}, satisfy the condition.
The talker port gate phases, which EPA keeps at zero, let the second step reach the floor
on these flow sets.

Theorem~\ref{thm:forest} does not need the integer data of Section~\ref{sec:model}, since its link delays and clock
offsets may be any real numbers. Its guarantee is limited to the stated settings and makes no claim for flow sets that
violate the forest condition. Appendix~\ref{app:C_proofs_analysis} discusses the remaining cases.

%% file: 06_evaluation.tex
\section{Evaluation}\label{sec:evaluation}

This section evaluates FPA against EPA and the floor, using flow sets both within and outside the conditions covered
by the results in Sections~\ref{sec:design} and~\ref{sec:analysis}.

\subsection{Setup}\label{sec:setup}

\begin{figure*}[t]
\centering
\includegraphics[width=\textwidth]{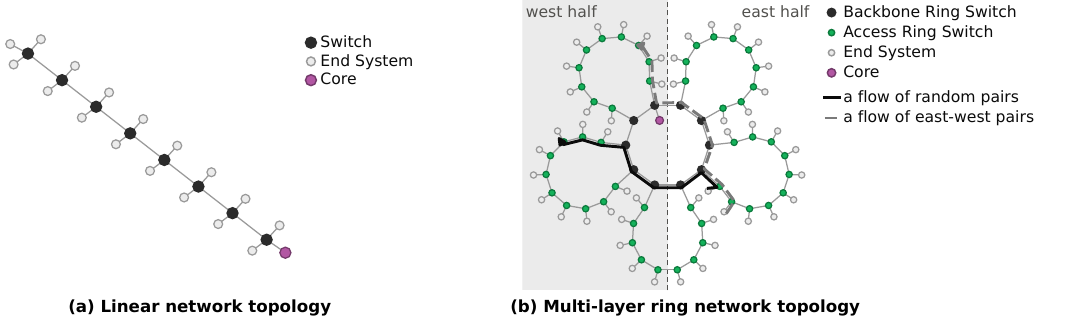}
\caption{Evaluation topologies, adapted from~\cite{paper1}. End stations are labeled End System, and Core is the common
root of the flow sets of that paper.}
\label{fig:topology}
\end{figure*}

The main scenario is the multi-layer ring of~\cite{paper1} (Fig.~\ref{fig:topology}), which that paper takes as a
typical IPRAN topology. Here its flows connect pairs of its 51 end stations, whereas all flows of that paper start or end
at one root. Each flow connects either a random ordered pair of end stations (random pairs) or a pair across the east
and west halves of the ring (east--west pairs). It follows a shortest path, and Fig.~\ref{fig:topology}(b) draws one
flow of each kind from the first sampled configuration with 100 flows. Each campaign has 1000 configurations with a
fixed flow count of 100, 200, 500 or 1000. Each configuration draws integer link delays from 0 to 25\us{} and clock
offsets from $-500$ to 500\us{} with the sampler of that paper, and $T=100$\us{}. The other scenarios of
Table~\ref{tab:scenes} use the same sampler and slot length. Every scheme runs on the same configurations, drawn with a
fixed seed per campaign, 42 for these campaigns.

The baseline is standard 3-queue CQF with all transmission offsets at zero. EPA, the method that FPA replaces, is the
procedure of Section~\ref{sec:epa} as~\cite{paper1} runs it on random regular graphs, whose flows can induce cycles.
The floor is the queuing delay of time-synchronized 2-queue CQF, which no offset assignment undercuts. The cycle-family
bound of Section~\ref{sec:excess} is a lower bound on the optimum. Two controls modify the first step of FPA and keep
its second step, each changing one design choice. The first, the directed-cycle control, breaks the directed cycles one
at a time. For each cycle it removes the port pair with the smallest flow count (flow-count keys) or with the smallest
product of flow count and the excess of the residual of the cycle (residual keys). The second, FPA with the flow-count
objective, chooses its forest by the total flow count of the removed port pairs instead of~$\Phi$.

For each scheme, a campaign reports the mean across configurations of the average queuing delay over flows. Reductions
are reported in percent or percentage points of the baseline, and excesses in percent of the floor. The share of an
excess that a scheme removes is the same under either normalization.

All queuing delays come from a Python implementation of the cycle-level delay model of~\cite{paper1}. It reuses the
model code of that paper, counts every EPD below $\varepsilon=10^{-6}$\us{} as zero and agrees with the exact model of
Section~\ref{sec:notation} for integer data and integer offsets. Across all 45900 configurations of rows 3 to 7 of
Table~\ref{tab:scenes}, 44 campaigns in all, the measured excess equals $\Phi(F)$ recomputed from the returned forest,
with a largest difference of 0\us{}. This is an implementation consistency check, not evidence for
Theorem~\ref{thm:decomp}. That paper validates its analysis by a packet-level OMNeT++/INET simulation on the linear
topology, in which the offset of an output port shifts the gate schedules of that port. In the same simulation on this topology, we also run forward and backward alignment as in the second step of
\mechname{}, which sets the talker port gate phases too, and every flow reaches its floor. The offsets fix the slot
mapping of each port pair, so the cycle-level queuing delay is the same under every feasible injection schedule
(Section~\ref{sec:epa}), and the model needs no injection schedule to compute it.

\begin{table}[t]
\centering
\caption{Evaluation scenarios. The linear and north--south ring flow sets and the random regular graphs are those
of~\cite{paper1}.}
\label{tab:scenes}
\footnotesize
\begin{tabular}{@{}l@{\hspace{0.8em}}r@{\hspace{0.8em}}l@{}}
\hline
Scenario & Configurations & Section \\
\hline
Linear and in-tree flow sets & 1000 each & \ref{sec:gain}\\
North--south ring flow set & 1000 & \ref{sec:gain}\\
IPRAN ring, 100 to 1000 flows & 8000 & \ref{sec:gain}\\
Ablation ladder on the IPRAN ring & 10000 & \ref{sec:where}\\
Multiplicity sweep & 15000 & \ref{sec:where}\\
Random regular graphs, degree 2 to 7 & 6000 & \ref{sec:distance}\\
Small instances, at most 14 ports & 6900 & \ref{sec:distance}\\
Equal time budget & 10000 & \ref{sec:budget}\\
Size sweep, 95 to 2880 ports & 1040 & \ref{sec:budget}\\
\hline
\end{tabular}
\end{table}

\subsection{The Gain over EPA}\label{sec:gain}

\begin{figure}[t]
\centering
\includegraphics[width=\columnwidth]{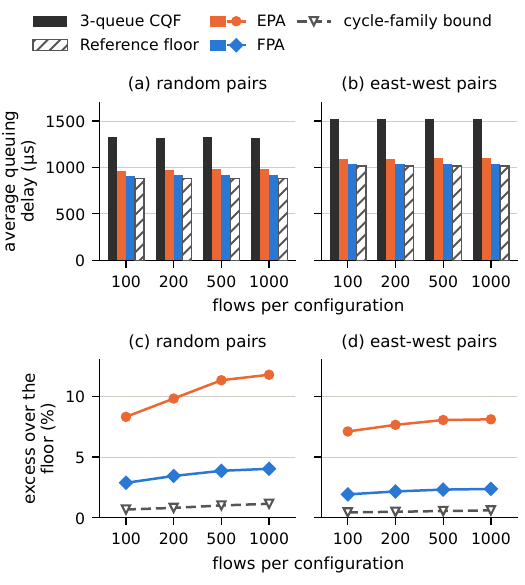}
\caption{Queuing delay on the IPRAN ring. 3-queue CQF is the baseline with zero offsets, Reference floor is the floor and
the cycle-family bound is a lower bound on the optimum.}
\label{fig:ring}
\end{figure}

The eight sampled campaigns on the IPRAN ring have 100 to 1000 flows between end stations. In each of them FPA removes
64.9\% to 65.9\% of the excess of EPA over the floor for random pairs and 70.7\% to 72.9\% for east--west pairs.
Relative to the floor (Fig.~\ref{fig:ring}(c) and (d)), the excess of EPA is 8.3\% to 11.8\% for random pairs and 7.1\%
to 8.1\% for east--west pairs. The excess of FPA is 2.9\% to 4.0\% and 1.9\% to 2.4\%, respectively.

In each campaign EPA lowers the average queuing delay by 25.3\% to 28.4\% of the baseline and FPA by 30.4\% to 31.9\%
(Fig.~\ref{fig:ring}(a) and (b)). The floor lies 33.1\% to 33.2\% below the baseline. FPA improves on EPA by 3.6 to 5.2
percentage points of the baseline for random pairs and by 3.5 to 3.8 for east--west pairs.

Every sampled configuration has at least 15 independent cycles in at most 2 weakly connected components, so neither the
forest condition of Theorem~\ref{thm:forest} nor the condition of Proposition~\ref{prop:fpa} on cycle rank holds.
Proposition~\ref{prop:fpa} then guarantees only that the average queuing delay of FPA never exceeds that of EPA in any
configuration. The global valve, which restores the offsets of EPA, acts in none of the 8000 configurations. In each of
them FPA is strictly below EPA, by at least 1.9 percentage points of the baseline.

The east--west flow sets illustrate why breaking directed cycles does not fully align a port dependency graph. They have
1 to 4 directed simple cycles but 15 to 47 independent cycles. Most independent cycles thus have mixed direction and
stay in the service graph of EPA. A cycle of mixed direction with nonzero residual leaves a port pair misaligned under
every assignment (Lemma~\ref{lem:invariant}). FPA removes one port pair per independent cycle, 15 to 47 where EPA
removes 1 to 4, and prices each by its flow count and residual. In the ring campaigns, on average 2.4 to 9.1 of the port
pairs that FPA removes per configuration have residual zero and cost nothing.

On the linear flow set of~\cite{paper1} (Fig.~\ref{fig:topology}(a)), which satisfies the forest condition of
Theorem~\ref{thm:forest}, EPA lowers the average queuing delay from 704.5\us{} under the baseline to 510.2\us{}. The
second step of FPA brings all 17000 flows of this campaign exactly to their floors, 470.6\us{} on average, as it does
for all 308392 flows of the in-tree campaign. These results check the implementation but are not evidence for
Theorem~\ref{thm:forest}. The port dependency graph of the north--south ring flow set of that paper has one undirected
cycle and no directed one. Its cycle rank is one, so FPA reaches the least excess there (Proposition~\ref{prop:fpa}).
Averaged over 1000 configurations, the least average queuing delay is 650.4\us{}, 0.1\% above the floor of 650.0\us{},
while EPA lies 5.1\% above the floor. In 986 of these configurations the least average queuing delay stays above the
floor.

\subsection{Where the Gain Comes From}\label{sec:where}

\begin{figure}[t]
\centering
\includegraphics[width=\columnwidth]{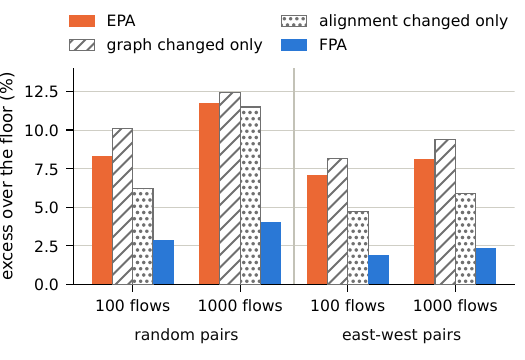}
\caption{Ablation of the two changes from EPA to FPA on the IPRAN ring, after the valve where there is one.}
\label{fig:ablation}
\end{figure}

An ablation ladder of four combinations compares the two changes that FPA makes to EPA, one to the service graph and one
to the alignment layer. Besides EPA and FPA, the graph changed only runs the per-port alignment of EPA on the forest,
and the alignment changed only runs the second step (Section~\ref{sec:second-step}) on the service graph of EPA. The
alignment changed only and FPA end with the global valve of the second step, which restores the offsets of EPA when it
acts. The graph changed only, like EPA, has no valve. The ladder runs on ten ring campaigns, and the readings that
follow use the four of Section~\ref{sec:gain} with random and east--west pairs of 100 and 1000 flows
(Fig.~\ref{fig:ablation}).

In these four campaigns the gain of FPA over EPA comes from the forest and the second step together. This is a reading
of differences along the paths of the ladder, not a causal separation. Under the per-port alignment of EPA the forest is
worse than the service graph of EPA, by 5.9 to 15.9\us{} on average. It is worse in 678 to 931 of the 1000
configurations of each campaign, while under the second step it is better. The second step on the service graph of EPA
also lowers the delay. Along this path, which changes the alignment layer first, it accounts for only 3.5\% to 46.1\% of
the gain of FPA over EPA, and the forest for the rest. The interaction of the two changes is positive in all 4000
configurations.

Along the other path, which changes the service graph first, most of the gain before the valve acts depends on the
talker port gate phases, which EPA keeps at zero. With these phases held at zero and before the valve acts, the forest
with the second step lies between 0.02 percentage points of the baseline above EPA and 1.7 below it. FPA itself lies 3.5
to 5.2 percentage points below EPA.

A multiplicity sweep sets the flow counts of the pairs of end stations by a Zipf law with exponent 0 to 2. It covers the
east--west and random pairs of the IPRAN ring and a random regular graph of degree 4. As the exponent grows, the share
of the excess of EPA that FPA removes rises from 71.7\% to 92.3\%, from 64.9\% to 90.7\% and from 33.5\% to 84.6\%,
respectively, a relative reading. On the two rings the gain of the residual objective over the flow-count objective
shrinks. As a share of the excess of FPA with the flow-count objective it falls from 35.2\% to 24.1\% and from 37.7\% to
25.9\%, respectively. In percentage points of the baseline it falls from 0.79 to 0.04 and from 1.39 to 0.05,
respectively. On the random regular graph it is not monotone as a share, with 31.5\% at exponent 0, 28.7\% at 1.5 and
36.0\% at 2. In percentage points of the baseline it falls from 3.58 to 0.09. Exponents of 1.5 and 2 also change the
graph, since pairs without flows leave it. A heavy tail widens the range of the flow counts, which every rule that reads
them can exploit, while the residual that the residual objective adds is set by the link delays.
\subsection{Distance to the Optimum}\label{sec:distance}

The distance of FPA to the optimum can be measured only where the optimum can be computed, but by
Theorem~\ref{thm:decomp} the cycle-family bound limits it on every configuration. In the eight ring campaigns the bound
lies 0.4\% to 1.1\% above the floor (Fig.~\ref{fig:ring}(c) and (d)). It places the average queuing delay of FPA at most
1.48\% to 2.85\% above the optimum in each campaign and at most 4.6\% in any configuration. These upper bounds, not
measured gaps, are shares of the optimal average queuing delay, floors included, not of the least excess.

\begin{figure}[t]
\centering
\includegraphics[width=\columnwidth]{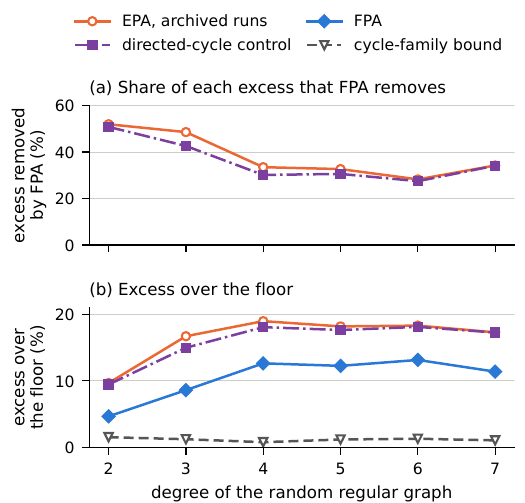}
\caption{Random regular graphs of degree 2 to 7. EPA results are taken from the archived runs of~\cite{paper1}, and the
directed-cycle control uses residual keys.}
\label{fig:rrg}
\end{figure}

On the random regular graphs of degree 2 to 7 of~\cite{paper1}, with 1000 configurations of 1000 flows at each degree,
FPA removes 28.2\% to 51.9\% of the excess of EPA over the floor (Fig.~\ref{fig:rrg}). This is 3.4 to 5.4 percentage
points of the baseline, since the floor lies 33.1\% below the baseline and EPA only 9.7\% to 19.0\% above the floor. The
remaining excess of FPA is 4.6\% of the floor at degree 2 and 11.4\% to 13.1\% at degree 4 and above. This rise is
consistent with the growth of the cycle rank. FPA removes one port pair per independent cycle, on average 41 at degree 2
and 319 at degree 7, and by Theorem~\ref{thm:decomp} only these pay excess. The remaining excess does not rise at every
degree, however, and the number of removed port pairs alone does not determine it (Section~\ref{sec:excess}). The
directed-cycle control with residual keys of Section~\ref{sec:setup} breaks only the directed cycles before the second
step. Its excess is 9.4\% to 18.1\% above the floor, against 9.7\% to 19.0\% for EPA, and FPA removes 27.5\% to 50.8\%
of it (Fig.~\ref{fig:rrg}).

In the archived runs of~\cite{paper1} EPA lowers the average queuing delay by at least 20\% of the baseline at every
degree. FPA runs on the same configurations. The cycle-family bound lies only 0.8\% to 1.5\% above the floor here, so it
leaves open how far FPA is from the optimum.

On 6900 small instances in five campaigns, with at most 14 ports and cycle rank 1 to 6, FPA attains the optimum in
93.4\% to 100\% of the instances of each campaign. On the 6696 instances with a positive least excess, the gap of FPA is
its excess above the floor minus the least excess, divided by the least excess. There the median gap is zero in every
campaign and the largest campaign mean is 1.3\%. In the worst instance the excess of FPA is 2.3 times the least excess.
On the other 204 instances the least excess is zero, and FPA reaches it. Exact methods exist for the minimum feedback
arc set problem~\cite{baharev2021mfas}, but the optimum of GAP is the least $\Phi$ over the spanning forests
(Section~\ref{sec:forests}), so we compute it by enumerating them. Some instances are random port dependency graphs
realized by sets of two-hop flows with uniform or Zipf-distributed flow counts. The others are subgraphs of the
east--west flow sets and of the random regular graphs of degree 2.

EPA attains the optimum on none of the 300 subgraphs with a directed cycle, and its excess there lies 445.2\% above the
least excess on average. Their cycle rank is one, so FPA is optimal there by Proposition~\ref{prop:fpa}. The
cycle-family bound reaches 100\% of the least excess at cycle rank one but on average only 56.1\% at cycle rank six. The
structured subgraph families include no instance with a directed cycle and cycle rank two or more. The readings on small
instances do not extend to full-size configurations.

\subsection{Search Budget and Running Time}\label{sec:budget}

When its exchange search ends with a complete scan, FPA stops at a forest that no single exchange improves. Searches
that restart from other forests or accept worse exchanges in the same neighborhood can still reach better forests, as
some of the runs below show. Three searches share with FPA its encoding by spanning forests, its single exchanges and
its objective $\Phi$. They are random restarts of the first-improvement exchange from random spanning forests (RR),
simulated annealing (SA) and FPA-R. FPA-R is an anytime extension that runs FPA and then such restarts in the remaining
time. On every weakly connected component it keeps the forest of least $\Phi$ among that of FPA and those of the
restarts.

\begin{figure}[t]
\centering
\includegraphics[width=\columnwidth]{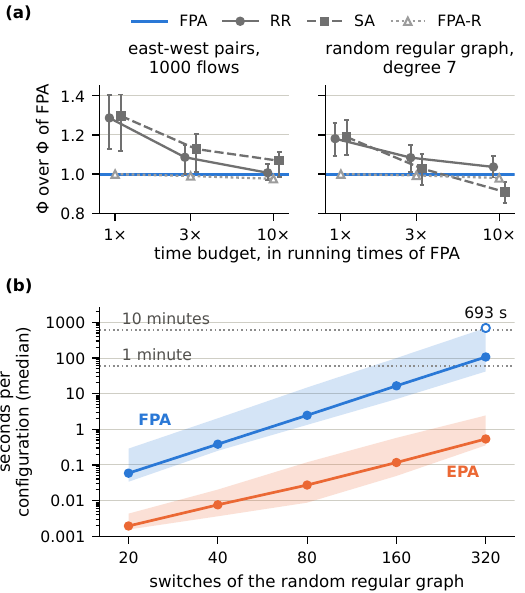}
\caption{Search budget and running time. (a) Points are means and bars span the 25th to the 75th percentile, with RR drawn
left of each budget and SA right of it. (b) Lines give the median of the six cell medians at each size, and bands give
their range.}
\label{fig:budget}
\end{figure}

Each search gets, per configuration, a time budget equal to the running time of FPA in the same Python implementation on
the same machine. It then gets three and ten times that budget, the latter on the first 200 configurations of each
scenario. The scenarios are the eight ring campaigns and the random regular graphs of degree 4 and 7, 1000
configurations each. At the budget of FPA, RR ends with a higher $\Phi$ than FPA in 83.3\% to 99.4\% of the
configurations of each scenario, and SA in 84.5\% to 99.4\%. Their mean ratios of $\Phi$ to that of FPA are 1.10 to 1.44
and 1.07 to 1.36, respectively (Fig.~\ref{fig:budget}(a)). At ten times the budget the mean ratio of RR is at most one
on five scenarios. They are the east--west pairs with 100, 200 and 500 flows, the random pairs with 100 flows and the
random regular graph of degree 4. SA then ends below FPA in 185 and 170 of the 200 configurations of the two random
regular graphs, respectively, with a mean ratio of 0.91 in each. For random pairs with 500 or 1000 flows both searches
still end above FPA in 68.5\% to 79.5\% of the configurations.

SA needs a temperature schedule and a random seed. Its schedule is chosen per scenario from nine pairs of start and end
temperatures on 20 held-out configurations at three times the budget. FPA-R never ends above FPA, by construction. It
ends below it in 1684 of the 10000 configurations at three times the budget and in 845 of the 2000 at ten times. It also
needs a seed and a budget, so determinism and freedom from parameters hold for FPA alone, which remains the formal
algorithm.

FPA runs offline when the flows or the topology change, so its running time adds to the configuration step and not to
the forwarding of frames. A size sweep on random regular graphs of degree 3, 5 and 7 with 5 or 25 flows per switch
covers 30 cells. They range from 95 to 2880 ports and from 157 to 13334 port pairs, with 50, 20 or 10 configurations per
cell and 1040 in all. Over this range the log-log slope of the median running time of FPA against the median of
$\nu nm^2$ is 0.57 with an $R^2$ of 0.998. The measured running time thus grows more slowly than the bound of
Section~\ref{sec:properties} over this bounded range. This is neither an asymptotic statement nor a claim that the bound
is loose. The exchange cap is reached in none of the 1040 configurations, so convergence sets these times. In the
largest cell FPA takes a median of 693 seconds per configuration (Fig.~\ref{fig:budget}(b)). Across the measured sizes
the median ratio of running times of FPA to EPA is 35 to 215, from 20 switches with 5 flows per switch to 320 switches
with 25. Each value is a median over the three degrees of the ratio per configuration, and single cells spread wider.
These times and ratios come from one process of this Python implementation on one machine, and the ratios compare
running times, not the quality of the forests.

%% file: 07_related.tex
\section{Related Work}\label{sec:related}

Related work schedules injections on a given slot mapping or configures the offsets or the cycle duration of
time-aligned CQF. Other work breaks cyclic dependencies with regulators or routing restrictions, or forwards frames by
explicit cycle identifiers (Table~\ref{tab:related}). FPA handles the cycles of the port dependency graph by changing
only the offsets and prices each removed port pair by the queuing delay that its residual forces.

\begin{table*}[t]
\centering
\caption{Related work and FPA. LCAN is the low-cost acyclic network algorithm, TCQF tagged CQF and CSQF cycle specified
queuing and forwarding. A dash marks what the checked sources do not state or what does not apply.}
\label{tab:related}
\scriptsize
\setlength{\tabcolsep}{3pt}
\begin{tabular}{@{}>{\raggedright\arraybackslash}p{62pt}>{\raggedright\arraybackslash}p{96pt}>{\raggedright\arraybackslash}p{84pt}%
>{\raggedright\arraybackslash}p{74pt}>{\raggedright\arraybackslash}p{68pt}>{\raggedright\arraybackslash}p{74pt}@{}}
\hline
Work & Problem & Decision variable & Sync and queues & Data-plane cost & Directly comparable \\
\hline
LCAN~\cite{thomas2019cyclic} & Worst-case bounds, least regulator cost & Regulator placement & Asynchronous, FIFO per class &
Regulator hardware & No, other objective \\
Turn-prohibition~\cite{starobinski2002turn} & Network calculus on any topology & Prohibited turns & -- & Up to 1/3 of turns
unusable & No, changes routes \\
Guidolin-Pina et al.~\cite{guidolinpina2024guardband} & Time alignment, least guard band & Buffer offsets, guard band &
Time-aligned, 2 buffers & Guard band at cycle ends & No, other objective \\
ITP~\cite{9155434} & Network throughput & Injection start times & Ping-pong queues of CQF & -- & No, other layer \\
CSQF~\cite{chen-detnet-sr-based-bounded-latency-02} & Bounded latency with flow aggregation & Sending cycle of each hop & Equal
cycles, 3 queues & Cycle identifiers in each packet & No, other variable, not implemented \\
TCQF~\cite{ietf-detnet-tcqf-01} & Bounded latency and jitter at scale & Preconfigured cycle mapping & $\ge3$ cycles, low clock
accuracy & Cycle tag in the header & No, other variable, not implemented \\
Eades et al.~\cite{eades1993fas} & Feedback arc set heuristic & Arcs breaking directed cycles & -- & -- & No, only inside EPA \\
Standard 3-queue CQF & -- & All offsets zero & Frequency sync, 3 queues & -- & Yes, same configurations \\
EPA~\cite{paper1} & Least average queuing delay of each port & Offsets on a service graph & Frequency sync, 3 queues &
Configuration only & Yes, same configurations \\
FPA (this paper) & Least average queuing delay, all offsets & All offsets, talker port gate phases included & Frequency sync, 3
queues & Offsets only & -- \\
\hline
\end{tabular}
\end{table*}

In the scheduling layer of~\cite{paper1}, on the slot mapping that the alignment layer fixes, ITP plans injection times
to raise throughput~\cite{9155434}. DeepCQF~\cite{cheng2022deepcqf}, MSS~\cite{guo2023mss} and NTOS~\cite{lin2025ntos}
schedule flows on CQF for schedulability. Since every feasible schedule on a mapping gives the same per-hop queuing
delay (Section~\ref{sec:epa}), they compose with FPA wherever its mapping admits one. TimeDRS also extends the queue
model for bursting flows~\cite{yang2023burstaware}, and Debnath et al.\ configure the cycles of multi-cycle CQF and the
injection time of each flow under time synchronization~\cite{debnath2025mcqf}, both different problems.

Guidolin-Pina et al.\ configure offsets too, for time-aligned CQF with two buffers per output port, to minimize the
guard band that absorbs misalignment at both cycle ends~\cite{guidolinpina2024guardband}. They also derive the least
cycle duration at which every packet received in a cycle can leave in the next~\cite{guidolinpina2024cycleduration}.
MCCQF runs several cycles for links of different rates~\cite{10279191}. CyclicSim evaluates CQF, a multi-cycle variant
and a variant with an additional queue, which often gives some TT flows larger delays and jitter than
CQF~\cite{debnath2025cyclicsim}. FPA keeps the slot length fixed and minimizes queuing delay under frequency
synchronization with three queues, so the problems differ.

Regulators, which reshape flows inside the network, and routing restrictions, both named in~\cite{paper1}, break every
cycle so that the worst-case delay can be analyzed. For per-flow regulators, the LCAN algorithm solves a weighted
minimum feedback arc set problem on a graph built like the port dependency graph. Each removed edge becomes a regulator
in the data plane~\cite{thomas2019cyclic}. Turn-prohibition instead forbids some turns, pairs of an input and an output
link at a node~\cite{starobinski2002turn}. FPA keeps the routes, and its removed port pairs still carry their flows.
Neither work shares the objective of FPA.

The decision version of the feedback arc set problem that LCAN and the Eades heuristic inside EPA~\cite{eades1993fas}
address is NP-complete~\cite{Karp1972}. GAP instead charges a removed port pair its flow count times the excess of its
residual, on cycles of either direction, and its optimum is the least $\Phi$ over the spanning forests
(Section~\ref{sec:forests}). With rational data Theorem~\ref{thm:np} holds in the exact model even without a directed
cycle, when the empty set is already a feedback arc set.

CSQF and TCQF carry the sending cycle in the packet, as segment
identifiers~\cite{chen-detnet-sr-based-bounded-latency-02} or as a cycle tag with a preconfigured
mapping~\cite{ietf-detnet-tcqf-01}. Krolikowski et al.\ route and schedule flows on CSQF to maximize traffic
acceptance~\cite{KROLIKOWSKI202133}. Wang et al.\ route and schedule flows across Time-Sensitive Networking and
Deterministic Networking domains with CQF and CSQF, aligning time slots to compensate for synchronization errors between
the domains~\cite{wang2026crossdomain}. These studies address different problems. Explicit cycle identifiers alone do
not change the phase-dependent queuing delay~\cite{paper1}. When every frame leaves in the first sending cycle that
starts at or after its receiving window closes, a transmission offset shifts the output cycle boundary under explicit
identifiers too. Both thus compose with FPA, TCQF directly and CSQF for cycle assignments following that rule.

GAP generalizes the problem of EPA~\cite{paper1} to the joint choice of all offsets, talker port gate phases included,
which that paper leaves to future work, and the per-port results of EPA stand. Only the baseline and EPA of
Table~\ref{tab:related} are directly comparable, sharing the model and objective of FPA. Section~\ref{sec:evaluation}
compares FPA with both and with equal-budget searches.

%% file: 08_conclusion.tex
\section{Conclusion and Future Work}\label{sec:conclusion}

Around every cycle of port dependencies, the link delays determine a residual that no offset removes. GAP's optimum is
the least excess that a spanning forest leaves after alignment, and with rational data its decision version is
NP-complete in the exact model. FPA uses local search to select an alignment spanning forest and then aligns it by
configuring the transmission offsets, talker port gate phases included. For nonempty flow sets with integer data, its
average queuing delay never exceeds that of EPA in any configuration. It reaches the floor when the port dependency
graph has no cycle of either direction. In each sampled campaign on the IPRAN ring with flows between end stations, FPA
removes 64.9\% to 65.9\% of EPA's excess over the floor for random pairs and 70.7\% to 72.9\% for east--west pairs.

Future work could jointly optimize the alignment and scheduling layers and incrementally realign the forest as flows
change. It could also test the robustness of the new configurations to measurement errors and synchronization drift, and
validate them in packet-level simulation and on a hardware testbed.

%% file: parts_order.tex
\section{The Cycle Residual Invariant, the Structure Result and the Complexity of GAP}\label{app:A_proofs_structure_complexity}\input{A_proofs_structure_complexity}
\section{The Two Steps of \mechname{} in Full and the Properties of \mechname{}}\label{app:B_proofs_design}\input{B_proofs_design}

\section{Lower Bounds, the Exact Decomposition and the Forest Condition}\label{app:C_proofs_analysis}\input{C_proofs_analysis}

%% file: A_proofs_structure_complexity.tex
\begin{proof}[Proof of Lemma~\ref{lem:invariant} (cycle residual invariant)]
By the EPD expression in Section~\ref{sec:notation}, $\sum_i\sigma_i\,\mathrm{EPD}_{a_i}(B)$ is congruent modulo $T$ to
$\sum_i\sigma_i(\kappa_{t_i}+B_{t_i}-B_{h_i})$, where $h_i$ is the head, or downstream port, of $a_i$. The transmission
offset terms telescope because $\sigma_i(B_{t_i}-B_{h_i})=B_{p_i}-B_{p_{i+1}}$ and $p_m=p_0$. The clock offset terms
telescope in the same way, since a port pair $(t,h)$ with $t=(u,v)$ and $h=(v,x)$ has the clock part $O_v-O_u$ in
$\kappa_t$, the clock offset at the node of $h$ minus that at the node of $t$. The remaining sum is
$\sum_i\sigma_iL_{t_i}=\rho(C)$. \qed
\end{proof}

\begin{proof}[Proof of Lemma~\ref{lem:structure} (structure result)]
Section~\ref{sec:forests} shows $J(\beta_F)=\Phi(F)$ for every spanning forest $F$. Conversely, fix an assignment $B$
and suppose that its aligned port pairs leave a weakly connected component of $D$ in several connected parts. Let $X$
be one such part. Every port pair with exactly one endpoint in $X$ has an EPD in $(0,T)$. Adding $\tau$ to all offsets
in $X$ increases by $\tau$ the EPD of each such port pair leaving $X$, decreases by $\tau$ the EPD of each one entering
$X$ and leaves all other EPDs unchanged. Until one of these port pairs becomes aligned, $J$ therefore changes linearly
with slope $w_{\mathrm{in}}-w_{\mathrm{out}}$, where $w_{\mathrm{in}}$ and $w_{\mathrm{out}}$ are the total flow counts
of the port pairs entering and leaving $X$, respectively. Shift in a direction that does not increase $J$ until the
first such port pair becomes aligned. Its excess becomes $0$, all previously aligned port pairs remain aligned and at
least two parts merge. After at most $|P|-c$ shifts, the aligned port pairs contain a spanning forest $F$ of $D$. The
resulting assignment differs from $\beta_F$ by a constant modulo $T$ on each tree, so both give every port pair the same
EPD. The original assignment thus satisfies $J(B)\ge\Phi(F)$. Since $D$ has finitely many spanning forests, $J$ attains
its minimum, equal to the least $\Phi(F)$. The residuals, and hence $\Phi$, depend only on $L$ and $T$, so this minimum
is independent of $O$. \qed
\end{proof}

\begin{formalpart}{Construction}\label{thm:np:construction}
Let $H=(V,E_H)$ be a simple graph with $E_H\ne\emptyset$ and a total order on
$V$. For each $v\in V$ create nodes $s_v,d_v$ and the link $\{s_v,d_v\}$. For each edge
$e=\{u,v\}$ with $u<v$ create a node $z_e$, the links $\{d_u,d_v\}$ and $\{d_v,z_e\}$, and the
flows $(s_u,d_u,d_v)$, $(d_u,d_v,z_e)$ and $(s_v,d_v,z_e)$. Set $T=2$, $L\equiv1$, $O\equiv0$.
\end{formalpart}

\begin{formalversion}{Theorem}{thm:np}\label{thm:np:formal}
For this instance $\min_BJ=|E_H|-\mathrm{mc}(H)$, where
$\mathrm{mc}(H)$ is the largest number of edges of $H$ cut by a bipartition of $V$. For an integer
$k$ and $K=7|E_H|-k$, the GAP-DEC instance is a yes-instance if and only if $\mathrm{mc}(H)\ge k$.
Hence GAP-DEC is NP-hard in the exact model, even when every flow has one port pair, every weight
is $1$ and $D$ has no directed cycle.
\end{formalversion}

\begin{formalpart}{Membership}\label{thm:np:membership}
GAP-DEC with rational data is in NP, so with Theorem 1 it is NP-complete. A
spanning forest $F$ is a certificate. By \eqref{eq:identity} and Lemma~\ref{lem:structure} the answer is yes if and only if
$T\,w(A)+\Phi(F)\le K$ for some $F$, and $\Phi(F)$ is computed in polynomial time from the
residual sums of the fundamental cycles.
\end{formalpart}

\begin{appcorollary}[Implemented model]\label{cor:implemented}
Scale the construction by $\lambda=|E_H|$ µs, that is,
$T=2|E_H|$ µs, $L\equiv|E_H|$ µs, $O\equiv0$, and take $K=|E_H|(7|E_H|-k)$ µs. For the implemented
model with $\varepsilon=10^{-6}$ µs, some $B$ has $\sum_fQ_f(B)\le K$ if and only if
$\mathrm{mc}(H)\ge k$. So GAP-DEC stays NP-hard in the implemented model.
\end{appcorollary}

\begin{proof}[Key steps of the proofs]
Each edge $e=\{u,v\}$ with $u<v$ yields the port pairs $X_u\to p_e$, $p_e\to q_e$ and $X_v\to q_e$, where
$X_v=(s_v,d_v)$ for every $v\in V$, $p_e=(d_u,d_v)$ and $q_e=(d_v,z_e)$. With integer data some integer assignment is
optimal. With $T=2$ and $\kappa\equiv1$, an integer assignment aligns a port pair exactly when the offsets of its two
ports differ in parity, and the port pair pays excess $1$ otherwise. The parities of the offsets $B_{X_v}$ define a
bipartition of $V$. If this bipartition does not cut an edge $e$, then $B_{X_u}\equiv B_{X_v}\pmod2$, an even number
of the three port pairs of $e$ are aligned and $e$ pays at least $1$. If the parities follow a maximum cut, the other
offsets can be chosen so that each uncut edge pays $1$ and each cut edge pays $0$, which attains
$|E_H|-\mathrm{mc}(H)$. Since $w(A)=3|E_H|$, Eq.~\eqref{eq:identity} gives $\sum_fQ_f(B)=6|E_H|+J(B)$, so some $B$
meets $K=7|E_H|-k$ exactly when $\mathrm{mc}(H)\ge k$. For Corollary~\ref{cor:implemented}, let $J_\varepsilon$ be
the total excess of the implemented model. For integer data, rounding $B$ at a uniformly random threshold shows
$J_\varepsilon(B)\ge\min_{B'}J(B')-\varepsilon(T-1)\,w(A)$. Scaling by $\lambda$ turns the tolerance $\varepsilon$
into $\varepsilon/\lambda$ on the unscaled instance, where $T=2$ and $w(A)=3|E_H|$, and multiplies $J_\varepsilon$ by
$\lambda$, so $J_\varepsilon(B)\ge\lambda(|E_H|-\mathrm{mc}(H))-3|E_H|\varepsilon$. Since $\mathrm{mc}(H)$ is an
integer and $3|E_H|\varepsilon<\lambda$, an assignment that meets the threshold $K$ of the implemented model forces
$\mathrm{mc}(H)\ge k$. Conversely, $\lambda$ times the integer assignment above has EPDs $0$ or $\lambda\ge\varepsilon$,
so its implemented excess is $\lambda(|E_H|-\mathrm{mc}(H))$ and it meets $K$ when $\mathrm{mc}(H)\ge k$. \qed
\end{proof}

%% file: B_proofs_design.tex
\begin{algorithm}[t]
\caption{The first step of \mechname{} line by line, with $R_E$ and $B^{\mathrm{EPA}}$ the removed port pairs and the
offsets of EPA.}
\label{alg:forest}
\footnotesize
\begin{tabular}{@{}r@{\hspace{0.5em}}p{0.9\columnwidth}@{}}
\multicolumn{2}{@{}p{0.95\columnwidth}@{}}{\textbf{Input} the port dependency graph $D=(P,A,w)$ and integer $L$, $O$
and $T$}\\
1 & $R_E\gets$ the feedback arc set that the unweighted Eades heuristic returns on $D$\\
2 & $B^{\mathrm{EPA}}\gets$ the per-port alignment of EPA on $D-R_E$\\
3 & \textbf{for} each weakly connected component $W$ of $D$ with a port pair, in the order of its least port name,
\textbf{do}\\
4 & \quad $F_A\gets$ EXCHANGE(POLISH($B^{\mathrm{EPA}}$ on $W$), $|A_W|$) \hfill{\footnotesize branch A}\\
5 & \quad $F_M\gets$ EXCHANGE(MSF$(W)$, $|A_W|$) \hfill{\footnotesize branch M}\\
6 & \quad \textbf{if} $\Phi_W(F_M)<\Phi_W(F_A)$ \textbf{then} $F_W\gets F_M$ \textbf{else} $F_W\gets F_A$
\hfill{\footnotesize a tie goes to A}\\
7 & $F\gets\bigcup_WF_W$ and $R\gets A\setminus F$\\
8 & \textbf{return} $F$, $R$ and $B^{\mathrm{EPA}}$\\
\multicolumn{2}{@{}p{0.95\columnwidth}@{}}{MSF$(W)$ is Kruskal's algorithm over the port pairs of $W$ in the order of
the key $(-w(a),\mathrm{tail},\mathrm{head})$}\\
\multicolumn{2}{@{}p{0.95\columnwidth}@{}}{POLISH$(B)$ on $W$}\\
1 & \textbf{if} $W$ has cycle rank $0$ \textbf{then} \textbf{return} all port pairs of $W$\\
2 & \textbf{repeat}\\
3 & \quad split the ports of $W$ into the parts that the port pairs with EPD $0$ under $B$ connect\\
4 & \quad \textbf{if} one part holds every port of $W$ \textbf{then} leave the loop\\
5 & \quad $X\gets$ the part, other than that of the least port of $W$, whose least port is least\\
6 & \quad $\mathit{out}$ and $\mathit{in}\gets$ the port pairs that leave $X$ and those that enter $X$, with
$e_a=\mathrm{EPD}_a(B)$\\
7 & \quad \textbf{if} $w(\mathit{in})\le w(\mathit{out})$ \textbf{then}
$\tau\gets\min(\{T-e_a\}_{a\in\mathit{out}}\cup\{e_a\}_{a\in\mathit{in}})$ and $B_p\gets(B_p+\tau)\bmod T$ for
$p\in X$\\
8 & \quad \textbf{else} $\tau\gets\min(\{e_a\}_{a\in\mathit{out}}\cup\{T-e_a\}_{a\in\mathit{in}})$ and
$B_p\gets(B_p-\tau)\bmod T$ for $p\in X$\\
9 & \textbf{return} the breadth-first forest of the port pairs with EPD $0$ from the least port of $W$, with neighbors
in the order of (port, port pair)\\
\multicolumn{2}{@{}p{0.95\columnwidth}@{}}{EXCHANGE$(F,\mathit{cap})$}\\
1 & \textbf{repeat}\\
2 & \quad $\beta\gets$ the potential of $F$ that is $0$ at the least port of each tree\\
3 & \quad \textbf{if} $\mathrm{res}_F(x)=0$ for every $x\notin F$, or $\mathit{cap}$ exchanges have been accepted,
\textbf{then} \textbf{return} $F$\\
4 & \quad \textbf{for} $x\notin F$ with $\mathrm{res}_F(x)\ne0$ in name order, and $y\in F$ on the fundamental cycle
of $x$ in name order, \textbf{do}\\
5 & \quad\quad \textbf{if} $\Phi(F-y+x)<\Phi(F)$ \textbf{then} $F\gets F-y+x$ and restart the loop\\
6 & \quad \textbf{return} $F$ \hfill{\footnotesize a complete scan without an improving exchange}\\
\end{tabular}
\end{algorithm}

\begin{algorithm}[t]
\caption{ALIGN, the second step line by line, which the proofs analyze, with the fallback $B^{\mathrm f}$
($B^{\mathrm{EPA}}$ for \mechname{}) and the set $\mathit{Mk}$ of written ports.}
\label{alg:align}
\footnotesize
\begin{tabular}{@{}r@{\hspace{0.5em}}p{0.9\columnwidth}@{}}
\multicolumn{2}{@{}p{0.95\columnwidth}@{}}{ALIGN$(G,D,S,T,\mathcal F,B^{\mathrm f})$}\\
0 & check the settings, and all checks pass for these settings\\
1 & $(H_1,\dots,H_K)\gets$ PRUNE$(S)$\\
2 & $\mathit{Mk}\gets\emptyset$\\
3 & $C\gets H_K$\\
4 & $Z\gets$ sorted $\{\arg\min_{p\in W}(\mathrm{in}_C(p),\mathrm{name}(p))\mid W$ a weakly connected component of $C$
with a port pair$\}$\\
5 & \textbf{for} $z\in Z$ \textbf{do} ALIGN-NODE$(z,C,\mathit{Mk})$\\
6 & record the start ports $Z$, or none when $Z$ is empty\\
7 & \textbf{for} $j=K-1$ \textbf{down to} $1$ \textbf{do} DEG1$(H_j,\mathit{Mk})$\\
8 & DEG1$(H_0,\mathit{Mk})$, where $H_0=S$\\
9 & \textbf{for} every port pair $a$ of $D$ \textbf{do} store $\mathrm{EPD}_a(B)$\\
10 & $M\gets\frac1{|\mathcal F|}\sum_{f\in\mathcal F}Q_f(B)$\\
11 & $M'\gets\frac1{|\mathcal F|}\sum_{f\in\mathcal F}Q_f(B^{\mathrm f})$\\
12 & \textbf{if} $M>M'+10^{-9}$ \textbf{then}\\
13 & \quad $B_p\gets B^{\mathrm f}_p$ for every port $p$, and store every EPD again\\
14 & \textbf{return} the record (start ports, core size, core components, valve flag, $M$, $M'$), with $B$ written
on $D$\\
\multicolumn{2}{@{}p{0.95\columnwidth}@{}}{DEG1$(H,\mathit{Mk})$}\\
1 & \textbf{for} $p$ in the ports of $H$, in the node order of $H$, \textbf{do}\\
2 & \quad \textbf{if} $\mathrm{in}_H(p)+\mathrm{out}_H(p)=1$ \textbf{then}\\
3 & \quad\quad \textbf{if} $\mathrm{in}_H(p)=1$ \textbf{then} \hfill{\footnotesize in-degree branch}\\
4 & \quad\quad\quad $r\gets$ the predecessor of $p$ in $H$\\
5 & \quad\quad\quad $B_p\gets\mathrm{EPD}_{r,p}(B)$ \hfill{\footnotesize forward alignment}\\
6 & \quad\quad\quad $\mathit{Mk}\gets\mathit{Mk}\cup\{p\}$\\
7 & \quad\quad \textbf{else}, $\mathrm{out}_H(p)=1$ \hfill{\footnotesize out-degree branch}\\
8 & \quad\quad\quad $s\gets$ the successor of $p$ in $H$\\
9 & \quad\quad\quad $B_p\gets(-\mathrm{EPD}_{p,s}(B))\bmod T$ \hfill{\footnotesize backward alignment}\\
10 & \quad\quad\quad $\mathit{Mk}\gets\mathit{Mk}\cup\{p\}$\\
\multicolumn{2}{@{}p{0.95\columnwidth}@{}}{PRUNE$(S)$}\\
1 & $X\gets$ a copy of $S$, and layers $\gets$ an empty list\\
2 & \textbf{repeat}\\
3 & \quad $Y\gets$ a copy of $X$\\
4 & \quad \textbf{for} each weakly connected component $W$ of $Y$, listed before any removal, \textbf{do}\\
5 & \quad\quad $Y_W\gets$ the subgraph of $Y$ on $W$\\
6 & \quad\quad \textbf{if} $|W|=2$ \textbf{then} remove from $Y$ each $p\in W$ with $\mathrm{in}_{Y_W}(p)=1$\\
7 & \quad\quad \textbf{else} $U\gets\{p\in W\mid\deg_{Y_W}(p)=1\}$\\
8 & \quad\quad\quad \textbf{if} $U\ne\emptyset$ and $|W|>1$ \textbf{then} remove $U$ from $Y$\\
9 & \quad append a copy of $Y$ to layers, and $X\gets Y$\\
10 & \textbf{until} every weakly connected component of $Y$ has at most one port or has no port of degree one\\
11 & \textbf{return} layers\\
\multicolumn{2}{@{}p{0.95\columnwidth}@{}}{ALIGN-NODE$(z,C,\mathit{Mk})$ writes the ports of one core component, as
described below}\\
\end{tabular}
\end{algorithm}

ALIGN-NODE writes the ports of one core component that has port pairs. Starting from $z$, it follows the port pairs of
the component in both directions. A port with port pairs into it in the core is written only after the upstream ports of
all these port pairs have been processed, and each port is written once. The port takes the per-port choice of
EPA~\cite{paper1} (Section~\ref{sec:second-step}), which sets its offset to the EPD of one of these port pairs. A port
without such a port pair keeps its offset.

The step numbers in Proposition~\ref{prop:fpa} below refer to ALIGN in Algorithm~\ref{alg:align}.

\begin{formalversion}{Proposition}{prop:fpa}\label{prop:fpa:formal}
Let the data be integers, $\mathcal F\ne\emptyset$, and $F$ the forest
returned by \mechname{}.
\begin{itemize}
\item[(a)] $D-R$ is a spanning forest, and steps 1--9 on it give $J=\Phi(F)$.
\item[(b)] $\Phi(F)\le J(B^{\mathrm{EPA}})$.
\item[(c)] The condition of step 12 is false, so the returned assignment is that of step 9, and its flow-weighted
  average queuing delay is at most that of $B^{\mathrm{EPA}}$ in every configuration, not flow by flow.
\item[(d)] If every weakly connected component of $D$ has cycle rank at most $1$, then
  $\Phi(F)=\min_BJ$.
\item[(e)] If EXCHANGE stops after a complete scan, no single exchange $F-y+x$ has smaller $\Phi$.
\item[(f)] \mechname{} makes no random choice and breaks every tie by port names or by the stored order of
  $D$, which the Eades heuristic and the per-port alignment of EPA read.
\end{itemize}
\end{formalversion}

\begin{proof}[Key steps of the proof]
(a) Polishing, Kruskal's algorithm and every exchange with $y$ on the fundamental cycle of $x$ give spanning forests, on
which steps 1--9 give $J=\Phi(F)$ (Theorem~\ref{thm:decomp}). (b) On a component of cycle rank zero, POLISH returns the
whole component, with $\Phi=0$. Otherwise, by the proof of Lemma~\ref{lem:structure}, polishing ends at some $B^*$ with
$J(B^*)\le J(B^{\mathrm{EPA}})$ and returns a forest $F_0$ with $\Phi(F_0)=J(B^*)$. Exchanges and the choice of branch
never raise $\Phi$. (c) With integer data the valve compares two integer sums divided by the number of flows, and
correctly rounded division is monotone, so (b) makes the condition of step 12 false. (d) $\Phi$ adds up over the weakly
connected components, and an exchange changes only one of them. A component of cycle rank zero has a single spanning
tree. On a component of cycle rank one with cycle $C$, the spanning trees are the $|C|$ ways of removing one port pair of
$C$, any two differ by a single exchange, and each accepted exchange strictly lowers $\Phi$. At most $|C|-1$ exchanges are
therefore accepted, fewer than the cap, and the search stops at a tree that no single exchange improves. Summed over the
components, these trees give the least $\Phi$, the optimum by Lemma~\ref{lem:structure}. (e) An exchange with
$\mathrm{res}_F(x)=0$ leaves $\Phi$ unchanged, and a complete scan tries every other one. (f) Every choice follows a
total order. \qed
\end{proof}

The bound $O(n^2+nm+m\log m+(m+1)\nu nm)$ of Section~\ref{sec:properties}, for $n$ ports, $m$ port pairs and cycle rank
$\nu$, follows term by term from Algorithms~\ref{alg:forest} and~\ref{alg:align}. The first three terms cover the Eades
heuristic, the per-port alignment of EPA, polishing, the forest of maximum flow count and the second step. The last term
accounts for the exchange search. A complete scan examines at most $\nu$ port pairs outside the forest, each with at most
$n-1$ forest port pairs on its fundamental cycle. Evaluating an exchange takes $O(m)$ time, and each branch runs at most
$m+1$ scans. Rebuilding the forest before a scan takes $O(n+m\log m)$ time, which the scan cost absorbs when $\nu\ge1$
because $m<n^2$. Without the cap of $m$ exchanges, integer data give a pseudo-polynomial bound on the number of accepted
exchanges, since each lowers the integer $\Phi$ by at least one.

%% file: C_proofs_analysis.tex
\begin{appproposition}[One cycle]\label{prop:cycle}
For every cycle $C$ and every $B$,
\begin{multline*}
\sum_{a\in C}w(a)\,\pi(\mathrm{EPD}_a(B))\ \ge\\ \beta(C):=\min_{a\in C}w(a)\,\pi\big(\sigma_a\rho(C)\bmod T\big).
\end{multline*}
\end{appproposition}

\begin{appcorollary}[Cycle families]\label{cor:family}
Let $C_1,\dots,C_k$ be cycles and $\lambda_j\ge0$ with
$\sum_{j\mid a\in C_j}\lambda_j\le1$ for every arc $a$. Then $J(B)\ge\sum_j\lambda_j\beta(C_j)$
for every $B$. In particular pairwise arc-disjoint cycles give $J(B)\ge\sum_j\beta(C_j)$, and they
may share ports.
\end{appcorollary}

\begin{proof}[Key steps of the proofs]
Let $r=\mathrm{res}(C)$. If $r=0$, then $\beta(C)=0$, so the bound holds trivially. Otherwise, define
$\pi_a=T-\mathrm{EPD}_a(B)$ for the misaligned port pairs of $C$, and let $X$ and $Y$ be the sums of $\pi_a$ over those
with $\sigma_a=-1$ and $\sigma_a=+1$, respectively. Lemma~\ref{lem:invariant} gives $X-Y\equiv r\pmod T$. If both
$X<r$ and $Y<T-r$, then $X-Y$ lies in $(r-T,r)$, which contains no value congruent to $r$. Hence $X\ge r$ or
$Y\ge T-r$. In the first case the port pairs with $\sigma_a=-1$ pay at least $r$ times their least flow count. In the
second case those with $\sigma_a=+1$ pay at least $T-r$ times theirs. Either amount is at least $\beta(C)$. For a cycle
family, the weighted bounds add up to a lower bound on $J$, since the terms of $J$ are nonnegative and the weights of the
cycles through any port pair sum to at most one. \qed
\end{proof}

\begin{formalversion}{Theorem}{thm:decomp}\label{thm:decomp:formal}
Let $S=D-R$ be a spanning forest, $F=A\setminus R$, and $B$ the
assignment after step 9 of ALIGN from $B\equiv0$ in exact arithmetic. Then
\[\sum_{f\in\mathcal F}Q_f(B)=T\,w(A)+\sum_{a\in R}w(a)\,\pi(\mathrm{res}_F(a)).\]
If $w(A)>0$, that is, some flow has a port pair, the flow-hop weighted average
$\bar Q=\sum_fQ_f(B)/\sum_fh_f$ is
\begin{multline*}
\bar Q=(1-r)\,T+\frac1{w(A)}\sum_{a\in R}w(a)\big(T+\pi(\mathrm{res}_F(a))\big),\\ r=\frac{w(R)}{w(A)}.
\end{multline*}
For every assignment $B'$ and every cycle family as in Corollary~\ref{cor:family},
$\sum_fQ_f(B')\ge T\,w(A)+\sum_j\lambda_j\beta(C_j)$, so $\Phi(F)-\sum_j\lambda_j\beta(C_j)$
bounds the excess of $B$ over an optimal assignment. With integer data
$T+\pi(\mathrm{res}_F(a))\le2T-1$, and $\bar Q\le T+r(T-1)$ when $w(A)>0$. For \mechname{}, $B$ is the
returned assignment (Proposition~\ref{prop:fpa}~(c)).
\end{formalversion}

\begin{proof}[Key steps of the proof]
On a spanning forest, pruning leaves a core without port pairs, so steps 1--9 align every port pair of $F$
(Section~\ref{sec:second-step}). By Lemma~\ref{lem:invariant}, every $a\in R$ then has EPD $\mathrm{res}_F(a)$.
Eq.~\eqref{eq:identity} gives the decomposition, and dividing by $w(A)=\sum_fh_f$ gives $\bar Q$. Combining
Eq.~\eqref{eq:identity} with Corollary~\ref{cor:family} gives the lower bound. With integer data a nonzero residual is at
least $1$, so $T+\pi(\mathrm{res}_F(a))\le2T-1$. \qed
\end{proof}

\begin{formalversion}{Theorem}{thm:forest}\label{thm:forest:formal}
Let $\mathcal F$ be a nonempty set of TT flows whose port dependency graph $D$ satisfies
the forest condition, let $T>0$, and let the link delays and clock offsets be arbitrary real
numbers. Run the second step of \mechname{} (Algorithm~\ref{alg:align}) on $D$ (deterministic start, one ALIGN-NODE
call per core component that carries a port pair, global valve on) from $B\equiv 0$ in exact arithmetic. Then the
returned assignment $B$ has
$\mathrm{EPD}_a(B)=0$ for every port pair $a\in A$, and every flow $f\in \mathcal F$ has queuing delay
$Q_f(B)=h_f T$. This is the floor of Eq.~\eqref{eq:floor}, the queuing delay of time-synchronized
2-queue CQF. Since $Q_f(B')\ge h_f T$ for every assignment $B'$, the returned assignment
minimizes the queuing delay of every flow at once, and hence also the flow-weighted average
queuing delay, over all transmission offset assignments of the delay model.
\end{formalversion}

\begin{proof}[Key steps of the proof]
Under the forest condition $D$ is its only spanning forest. As in the proof of Theorem~\ref{thm:decomp}, steps 1--9
align every port pair of $D$. Every flow $f$ then has $Q_f(B)=h_fT$, its floor, so $Q_f(B)\le Q_f(B^{\mathrm{EPA}})$.
The condition of step 12 is therefore false. The global valve does not act, and ALIGN returns this $B$. \qed
\end{proof}

The proof of Theorem~\ref{thm:forest} covers forests with several weakly connected components, which the evaluation
does not measure. The theorem does not cover flow sets whose port dependency graph has no directed cycle but violates
the forest condition, other settings of the second step of \mechname{}, runs in floating-point arithmetic or the empty
flow set. The other settings are a random start port, a single ALIGN-NODE call instead of one per core component, a
valve that is off and a start from offsets that are not all zero. In floating-point arithmetic, rounding can leave an
EPD just below $T$ instead of $0$, which the tolerance $\varepsilon$ of the implemented model (Section~\ref{sec:setup})
does not absorb. The empty flow set is excluded because the valve divides by the number of flows.

The north--south ring flow set of~\cite{paper1} has no directed cycle, as that paper states, but its port dependency
graph has one cycle of mixed direction. Theorem~\ref{thm:forest} therefore does not cover it. With integer data
\mechname{} still reaches the least excess there by Proposition~\ref{prop:fpa}, since its port dependency graph has
cycle rank one. The second step of \mechname{} run on the whole port dependency graph reaches it as well when
$T\le2^{49}/5$, which keeps one floating-point comparison of the implementation exact.

\begin{appcorollary}[Conditional bound]\label{cor:conditional}
Let $S=D-R$ have no
directed cycle, let the data be integers with $w(A)>0$, and run steps 1--9 from $B\equiv0$ in exact
arithmetic. Let $\gamma\ge0$ be such that every port $q$ written by ALIGN-NODE satisfies the
per-port bound
\[\sum_{a\in I_q}w(a)\,d_0(\mathrm{EPD}_a)\le\gamma\,T\sum_{a\in I_q}w(a),\]
where $I_q$ is the set of in-arcs of $q$ in the core $H_K$. With the shares $r=w(R)/w(A)$,
$c=w(H_K)/w(A)$ and $p=1-r-c$,
\[\bar Q\le2r\,T+p\,T+c\,\gamma\,T.\]
If $H_K$ has no arc, ALIGN-NODE writes no port, every $\gamma\ge0$ qualifies, and $c=0$.
\end{appcorollary}

\begin{proof}[Key steps of the proof]
Every port pair of $S$ outside the core $H_K$ is the only port pair of one reinserted port at its layer. Writing that
port aligns the port pair, and no later write undoes the alignment, so the port pair ends with hop delay $T$. Every core
port pair enters a port that ALIGN-NODE writes. Grouped by their downstream ports, the core port pairs add at most
$\gamma T\,w(H_K)$ to $\sum_fQ_f(B)$ by the per-port bound. Each port pair of $R$ has hop delay $d_0<2T$. Summing the
three groups and dividing by $w(A)$ gives the bound. This conditional bound applies to the assignment of steps 1--9 of
ALIGN, not to the per-port alignment of EPA. It assumes no particular value of $\gamma$. \qed
\end{proof}